\documentclass[letterpaper]{article} 
\usepackage[ccby,preprint]{aaai2027}
\usepackage[hyphens]{url}  
\usepackage{graphicx} 
\usepackage{natbib}  
\usepackage{caption} 
\usepackage{algorithm}
\usepackage{algorithmic}

\usepackage{newfloat}
\usepackage{listings}
\DeclareCaptionStyle{ruled}{labelfont=normalfont,labelsep=colon,strut=off} 
\floatstyle{ruled}
\newfloat{listing}{tb}{lst}{}
\floatname{listing}{Listing}

\usepackage{longtable}
\usepackage{booktabs}

\title{Bakers and Millers with Participation Costs}
\author{
    Morteza Alimi\textsuperscript{\rm 1},
    Merlin de la Haye\textsuperscript{\rm 2},
    Pascal Lenzner\textsuperscript{\rm 1},
    \v{S}imon Schierreich\textsuperscript{\rm 3,4},\\
    Alexander Skopalik\textsuperscript{\rm 5},
    Marcus Wunderlich\textsuperscript{\rm 1}
}
\affiliations {
    \textsuperscript{\rm 1}University of Augsburg, Augsburg, Germany\\
    \textsuperscript{\rm 2}Hasso Plattner Institute, University of Potsdam, Potsdam, Germany\\
    \textsuperscript{\rm 3}AGH University of Krakow, Krakow, Poland\\
    \textsuperscript{\rm 4}Czech Technical University in Prague, Prague, Czechia\\
    \textsuperscript{\rm 5}University of Twente, Twente, The Netherlands\\
    morteza.alimi@uni-a.de, merlin.delahaye@hpi.de, pascal.lenzner@uni-a.de, schiesim@fit.cvut.cz,\\
    a.skopalik@utwente.nl, marcus.wunderlich@uni-a.de
}

\usepackage{xspace}
\usepackage{etoolbox}
\usepackage{titlecaps}
\Addlcwords{and with the a an}

\usepackage{amssymb}
\usepackage{pifont} 
\usepackage{mathtools}
\usepackage{nicefrac}
\usepackage{multirow,makecell}
\usepackage{amsthm}

\usepackage{graphicx}
\usepackage{tikz}
\usetikzlibrary{positioning, arrows.meta, calc, decorations.pathreplacing, fit, backgrounds}
\usepackage{xcolor}
\usepackage[most]{tcolorbox}

\usepackage{cleveref}

\usepackage[inline]{enumitem}

\usepackage{tabularx}
\usepackage{booktabs}
\newcolumntype{Y}{>{\centering\arraybackslash}X}

\usepackage{comment}
\usepackage{todonotes}

\newcommand{\probName}[1]{\textsc{#1}\xspace}
\newcommand{\gameName}[1]{\emph{\titlecap{#1}}\xspace}

\newcommand{\agents}{\mathcal{A}}
\newcommand{\numAgents}{n}

\newcommand{\bakers}{\mathcal{B}}
\newcommand{\numBakers}{\numAgents^\bakers}
\newcommand{\millers}{\mathcal{M}}
\newcommand{\numMillers}{\numAgents^\millers}

\newcommand{\locations}{\mathcal{L}}
\newcommand{\location}{L}
\newcommand{\numLocations}{m}

\newcommand{\cost}{p}

\newcommand{\profile}{\vec{s}}
\newcommand{\action}{s}

\newcommand{\agentsCount}{\numAgents^{\agents}}
\newcommand{\bakersCount}{\numAgents^{\bakers}}
\newcommand{\millersCount}{\numAgents^{\millers}}

\DeclareMathOperator{\OPT}{OPT}
\DeclareMathOperator{\EQ}{EQ}
\DeclareMathOperator{\PoA}{PoA}
\DeclareMathOperator{\PoS}{PoS}
\DeclareMathOperator{\SW}{SW}

\newcommand{\util}{u}

\newcommand{\IRC}{\mathcal{C}}
\newcommand{\IMTF}{\mathcal{F}}

\newcommand{\N}{\mathbb{N}}

\newcommand{\R}{\mathbb{R}}

\newcommand{\Oh}[1]{{\mathcal{O}\mathopen{}\left(#1\right)}}

\NewDocumentCommand{\cc}{ O{} O{} m }{\mbox{%
    \expandafter\ifx\expandafter\relax\detokenize{#2}\relax\else{#2-}\fi%
    \textsf{#3}%
    \expandafter\ifx\expandafter\relax\detokenize{#1}\relax\else{-#1}\fi%
    }\xspace}
\newcommand{\DeclareComplexityLowerBound}[1]{%
  \expandafter\newcommand\csname #1\endcsname{\cc{#1}}%
  \expandafter\newcommand\csname #1h\endcsname{\cc[hard]{#1}}%
  \expandafter\newcommand\csname #1hness\endcsname{\cc[hardness]{#1}}%
  \expandafter\newcommand\csname #1c\endcsname{\cc[complete]{#1}}%
  \expandafter\newcommand\csname #1cness\endcsname{\cc[completeness]{#1}}%
}
\newcommand{\DeclareComplexityLowerBoundParam}[2]{%
  \expandafter\newcommand\csname #1\endcsname[1][#2]{\cc{#1[##1]}}%
  \expandafter\newcommand\csname #1h\endcsname[1][#2]{\cc[hard]{#1[##1]}}%
  \expandafter\newcommand\csname #1hness\endcsname[1][#2]{\cc[hardness]{#1[##1]}}%
  \expandafter\newcommand\csname #1c\endcsname[1][#2]{\cc[complete]{#1[##1]}}%
  \expandafter\newcommand\csname #1cness\endcsname[1][#2]{\cc[completeness]{#1[##1]}}%
}
\newcommand{\DeclareComplexityUpperBound}[1]{
  \expandafter\newcommand\csname #1\endcsname{\cc{#1}}%
}

\DeclareComplexityLowerBound{NP}
\DeclareComplexityLowerBound{paraNP}
\DeclareComplexityLowerBound{coNP}
\DeclareComplexityLowerBoundParam{W}{1}
\DeclareComplexityLowerBoundParam{coW}{1}
\DeclareComplexityUpperBound{FPT}
\DeclareComplexityUpperBound{XP}
\DeclareComplexityLowerBound{PPAD}
\DeclareComplexityLowerBound{PPA}

\newtheorem{lemma}{Lemma}
\newtheorem{example}{Example}
\newtheorem{observation}{Observation}
\newtheorem{observation*}{Observation*}
\Crefname{observation}{Observation}{Observations}
\newtheorem{corollary}{Corollary}
\Crefname{corollary}{Corollary}{Corollaries}
\newtheorem{definition}{Definition}
\Crefname{definition}{Definition}{Definitions}
\usepackage{thmtools}
\usepackage{thm-restate}

\newtheorem{claim}{Claim}
\Crefname{claim}{Claim}{Claims}

\usepackage{pict2e}
\newcommand{\opentriangle}{\raisebox{0.2pt}{\makebox[0.77778em]{\setlength{\unitlength}{0.6em}\linethickness{0.4pt}\begin{picture}(1,1)\polygon(0,0)(1,0)(1,1)\end{picture}}}}
\newenvironment{proofsketch}[1]{\noindent\emph{Proof sketch.}\hspace{0.15cm}#1}{\hfill$\opentriangle$\medskip}

\newif\ifshortJournalName
\shortJournalNamefalse
\newif\ifshortConferenceName
\shortConferenceNamefalse

\makeatletter
\newcommand{\formatConferenceAbbr}[2]{{#1}~'\@gobbletwo#2}

\makeatother

\begin{document}

\maketitle

\begin{abstract}
    Imagine a group of buyers and sellers, each deciding which of several competing marketplaces to attend. A seller is drawn to a marketplace crowded with buyers but with few rival sellers, whereas a buyer prefers one with many sellers---and thus more choice and lower prices---but few competing buyers; in short, each agent wants to be where the opposite type is plentiful, and its own type is scarce. Such settings are captured by a model at the intersection of economics and computation, known in the literature as the \emph{Bakers and Millers Game}.

    We enrich this basic model with two realistic features: a cost that an agent pays to travel to a location, capturing entry or transportation barriers, and a \emph{home location}, i.e., an outside option that allows agents to abstain from the market.
    For this novel setting, the contribution of this paper is threefold. First, we show that the resulting game always admits a pure Nash equilibrium (PNE). As this equilibrium contains no agents participating in the market, we further investigate the computational complexity of deciding whether a \emph{non-trivial} PNE exists. 
    Second, we provide a sharp class-level boundary for the existence of the \emph{finite-improvement property} (FIP), i.e., when better-response dynamics are guaranteed to converge to a PNE. 
    Our characterization rests on a novel technique for ruling out the FIP: we encode an abstraction of the game as a system of linear inequalities and invoke Gordan's lemma to connect infeasibility of the system with the absence of the FIP---a technique of independent interest. Third, we investigate the impact of requiring stability on the social welfare.
\end{abstract}

\section{Introduction}

Markets are the main means for facilitating trade, from weekend grocery shopping in the downtown street market to selecting which online platform to trade on. But which market is the most profitable one to attend? At a high level, this fundamental question can be studied as a group formation game of selfish agents, similar to the well-studied \emph{hedonic games}~\cite{HedonicGames1,HedonicGames2}. We have two types of agents, buyers and sellers, and each agent faces the strategic choice of selecting one of several possible market locations to join. After all participants have made their choice, we can think of the populated markets as groups that have been formed. Within each group, the utility of a participant depends solely on the type composition in that market, i.e., how many other buyers and sellers have joined the same location. Buyers prefer a rich choice of alternatives for shopping, i.e., markets with many sellers. However, since demand increases price, they also aim to avoid too many other competing buyers. For sellers, the situation is reversed: they prefer locations with many buyers, but they want to avoid competition by other sellers. This fundamental setting, called the \emph{Bakers and Millers Game}, was originally studied as a special case of \emph{Fractional Hedonic Games}~\cite{aziz2014fractional} and has recently been studied in the context of location restrictions, i.e., that not every participant can join every possible location~\cite{KrogmannLS2025,entropypotential26}. Interestingly, this setting can also be seen as a \emph{facility location} problem: facilities (sellers) strategically select a location to open their store to attract clients (buyers) that selfishly select which store to patronize~\cite{vetta2002nash,twostageKrogmannLMS21,twostageKrogmannLS23,twostageKrogmannLSUV24}.
The viewpoint of facility location adds another important feature: location costs. In the classical optimization setting, the facility location problem asks to open a set of facilities, each with a location-dependent opening cost, to achieve an optimal trade-off between total opening costs and the quality of service for the clients. Opening costs for the sellers arise naturally as, typically, markets charge a certain fee for the right to trade, and also transportation costs play a role. However, buyers also face costs, which could be entry fees like in trade fairs or simply travel costs to reach the market. 

In this paper, we augment the classical Bakers and Millers Game with participation costs, which can be individual for each buyer and seller. This viewpoint of participation costs also yields another realistic feature: agents could decide not to participate at all in the trade, i.e., they could decide on an outside option: to stay at home. 
To the best of our knowledge, the view of locations with participation costs opens up a novel direction of research for Hedonic Games. We explore this natural setting for the Bakers and Millers Game and investigate the impact on equilibria and game dynamics. We find that the exact type of costs has a severe influence, and we give an almost complete overview. Interestingly, opening costs can be used to model location restrictions. Thus, our model generalizes recently studied variants. Beyond physical markets, the model also captures competing online platforms: in ride-hailing, customers and drivers choose between platforms, prefer many agents of the other side and few of their own, pay side-specific fees, and may use no platform at all; similarly, on dating apps the ratio between the two sides influences the quality of service.

\subsection{Related Work}
The \emph{Bakers and Millers Game} falls into the well-studied area of \emph{Hedonic Games}, initiated by \citet{HedonicGames1,HedonicGames2}, in which agents choose coalitions, and their utility depends only on the co-members of their coalition. It was first introduced as an example for \emph{Fractional Hedonic Games} \cite{aziz2014fractional}, where the agents of different types aim to be in a coalition with as many opposite-typed agents as possible.
It is known that, in Fractional Hedonic Games, every instance with non-negative weights admits at least one pure Nash equilibrium (PNE)~\cite{bilo2018nash}.
\citet{KrogmannLS2025} studied a more general version of the Bakers and Millers Game with a bounded number of locations and where the bakers have a restricted set of locations they can choose from, while millers can freely choose. 
Even if not all agents can join one location, they show that there is always a PNE. This result was recently improved and simplified by \citet{entropypotential26}, who gave a potential function for the Bakers and Millers Game that converges in cubic time.

The idea of using a utility function that depends on the type-distribution of agents within the same coalition is considered in several models of group formation games, e.g., \emph{Resource Selection Games} \cite{resourceSelction23} and \emph{Hedonic Diversity Games} \cite{hedonicDiversityGames19,GANIAN2023104017}.
For Resource Selection Games, where homophilic agents choose among a set of identical resources to maximize the fraction of same-typed agents, the same potential function from \citet{entropypotential26} shows the existence of a PNE and fast convergence of improving response dynamics. 
On the other hand, in Hedonic Diversity Games, PNE existence is not guaranteed. In comparison to the previous models, there, agents only have \emph{ordinal} preferences over their type fraction, which can be used to build a small instance with two agents that does not admit a PNE. 

Another class of models that incorporate type-dependent utility functions are \emph{Schelling Games}~\cite{AGARWAL2021103576,SchellingGames18,continuousschelling}, where typed agents choose nodes on a graph to optimize the fraction of same-typed agents in their neighborhood; see, for example, the works of  \citet{Narayanan2025} and \citet{ijcai2022p12} for agents with diversity-seeking and single-peaked preferences over the type fraction. 

To the best of our knowledge, there are only a few related models where agents also have preferences over locations. 
A prominent example is the \emph{Group Activity Selection Problem} \cite{DarmannEKLSW18,GASP_19,FlamminiV22}, where agents have ordinal preferences over pairs $(a,k)$, where $a$ is a possible activity to choose from and $k$ is the number of co-participants at $a$. An additional void-activity makes this model closely related to ours, as the utility function induces an ordinal ranking over these pairs, and the home location can be mapped to the void-activity.
However, the ordinal preferences allow a similar example as in the Hedonic Diversity Games where no PNE exists.

Agents' preferences over locations can also be induced by prices or costs individually charged by the locations (either phrased as location-dependent opening costs or agent-individual travel costs). 
One of the first models in this line of research is the \emph{Competitive Facility Location Game} by \citet{vetta2002nash}, where selfish agents want to construct facilities at various locations that charge individual costs but provide some profit. There, agents choosing the same locations compete for market dominance, and only one agent gets utility per location. 
More recently, Krogmann et al. 
\shortcite{twostageKrogmannLMS21,twostageKrogmannLS23,twostageKrogmannLSUV24} studied other facility location games as sequential games with two stages, where first the facility agents choose a node on a graph and then, in the second stage, selfish client agents choose one of the facilities. There, the nodes in the graph correspond to the locations, which may differ by their placement in the graph. Note that our model can be seen as a simultaneous version of this game. For an overview of more models for competitive facility location, we refer to the survey by \citet{eiselt1993competitive}.

Note that location-dependent costs move our model outside of hedonic games, as utilities no longer depend on the coalition only. To the best of our knowledge, no studied model lies in between; the closest are the type-composition games of \citet{entropypotential26}, which have no costs.

\subsection{Our Contribution}
We augment the Bakers and Millers Game with individual participation costs and an
outside option, and chart how the structure of the costs governs existence,
dynamics, and efficiency. Since opening costs can encode location restrictions,
our model subsumes the recently studied restricted setting.

\subparagraph{Equilibria Existence.}
With a free home, the trivial all-home profile is always a PNE. We, therefore, ask for \emph{non-trivial} equilibria, in which
some agents actually trade, and give a linear-time, necessary, and
sufficient existence condition. In contrast, computing a
\emph{welfare-optimal} equilibrium is~\NPh already with two distinct~costs.

\subparagraph{A Complete Convergence Picture.}
We fully characterize when improving-response dynamics converge:
at the level of cost classes, the finite improvement property holds if and only if costs are
location-uniform. Uniform costs admit an ordinal potential, whereas a single
location charging a differing price suffices to create an improving-response
cycle.

\subparagraph{A Certificate-to-Cycle Method.}
To prove the negative side, we develop a reusable technique that reduces the
existence of an improving-response cycle to the feasibility of a homogeneous
linear system, via Gordan's lemma. Either the system yields a
potential ruling out all cycles, or it exposes an explicit cycle. This turns a
search over dynamics into a single linear-algebraic check and is of independent interest.

\subparagraph{Computation and Quality of Equilibria.}
Finally, we bound equilibrium efficiency across the cost hierarchy. The price of
stability is at least $\nicefrac{\numAgents}{2}$, where $n$ is the number of agents, and becomes unbounded once prices may depend on type, while balanced low-cost instances can admit near-optimal equilibria. On the algorithmic
side, socially optimal profiles are computable in polynomial time for nearly all subclasses we consider.

\section{Preliminaries}

By $\N$ we denote the set of all positive integers, and we set $\N_0 = \N \cup \{0\}$. For a natural number $i\in\N$, we use $[i] = \{1,\ldots,i\}$ and $[i]_0 = [i] \cup \{0\}$. Finally, for $i,j\in \N_0$, $i \leq j$, the \emph{interval} $[i,j]$ is the set $\{i,i+1,\ldots,j\}$.

We consider a set of $\numAgents$ \emph{agents} $\agents = \bakers \sqcup \millers$, where agents of $\bakers$ are called \emph{bakers} and agents of $\millers$ are called \emph{millers}. We use $\numBakers = |\bakers|$ and $\numMillers = |\millers|$. Additionally, we have a set $\locations = \{L_0,L_1,\ldots,L_{\numLocations-1}\}$ of $\numLocations \geq 1$ locations. The location $L_0$ is called the \emph{home location} or just \emph{home}. For every agent~$a\in\agents$, we know its \emph{participation cost} function~$\cost_a\colon \locations \to \R_0^+$, representing the expenditure agent~$a$ experiences when using location~$L\in\locations$.

In \gameName{Bakers and Millers Game} (BMG) $\Gamma = (\bakers,\millers,\locations,(\cost_a)_{a\in\agents})$, each agent $a$ selects one of the available locations. Formally, a \emph{locations profile} is a vector $\profile = (\action_1,\ldots,\action_\numAgents) \in \locations \times \cdots \times \locations$, where for every agent $a\in\agents$, we have its location $\action_a$. Given profile $\profile$ and location $\location\in\locations$, we denote by $\bakersCount_\location(\profile)$ the number of bakers choosing location $\location$ and by $\millersCount_\location(\profile)$ the number of millers choosing this location, respectively. 
The total number of agents choosing location $\location\in\locations$ is then denoted by $\agentsCount_\location(\profile) = \bakersCount_\location(\profile) + \millersCount_\location(\profile)$. Location $L\in\locations\setminus\{L_0\}$ is called \emph{active} in $\profile$ if $\agentsCount_L(\profile) \geq 1$.

The utility of agent $a\in\agents$ in profile $\profile$ is denoted by~$\util_a(\profile)$, and depends on the ratio between the opposite-type and same-type agents choosing the same location as $a$, except for home. Formally, the utility of agent~$a$ is 
\begin{equation}\label{eq:utility}
    \util_a(\profile) = \begin{cases}
        -\cost_a(L_0) & \text{if } \action_a = L_0,\\[2mm]
        \frac{\millersCount_{\action_a}(\profile)}{\bakersCount_{\action_a}(\profile)} - \cost_a(\action_a) & \text{if } a\in\bakers \text{, and}\\[3mm]
        \frac{\bakersCount_{\action_a}(\profile)}{\millersCount_{\action_a}(\profile)}  - \cost_a(\action_a) & \text{if } a\in\millers,
    \end{cases}
\end{equation}

where $p_a(L_0)$ is the home cost of agent $a$. Throughout this paper, we set this home cost to $p_a(L_0)=0$ and leave other home costs to future work.
Note that the utilities in \Cref{eq:utility} are always well-defined: whenever an agent $a$ chooses a location $\action_a \neq L_0$, agent $a$ itself contributes to the own-type count at $\action_a$, so the denominator ($\bakersCount_{\action_a}(\profile)$ for a baker, $\millersCount_{\action_a}(\profile)$ for a miller) is at least one and the ratio never divides by zero.
The ratio can be read as the expected number of trading partners per agent, measured in the same unit as the costs; this justifies cardinal utilities and makes utilitarian welfare meaningful.

\begin{example}\label{ex:running}
    Consider the game $\Gamma$ with three bakers $\bakers = \{b_1, b_2, b_3\}$ and a single miller~$\millers = \{m_1\}$ and locations $\locations = \{L_0, L_1\}$. The participation costs for all agents are $\cost_a(L_1) = \nicefrac{1}{10}$.
    Consider the profile $\profile = (L_0, L_1, L_1, L_1)$.
    The resulting utilities are
    \begin{align*}
        \util_{b_1}(\profile) &= -\cost_{b_1}(L_0) = 0, \\[1mm]
        \util_{b_2}(\profile) = \util_{b_3}(\profile)
            &= \frac{\millersCount_{L_1}(\profile)}{\bakersCount_{L_1}(\profile)} - \cost_{b_2}(L_1)
            = \nicefrac{1}{2} - \nicefrac{1}{10} = 0.4, \\[1mm]
        \util_{m_1}(\profile)
            &= \frac{\bakersCount_{L_1}(\profile)}{\millersCount_{L_1}(\profile)} - \cost_{m_1}(L_1)
            = \nicefrac{2}{1} - \nicefrac{1}{10} = 1.9.
    \end{align*}
\end{example}

We study several natural restrictions of the \gameName{Bakers and Millers Game}, obtained by limiting how the participation cost $\cost_a(L)$ may depend on the agent $a$ and on the location $L$. Throughout, we call $L_1,\ldots,L_{\numLocations-1}$ the \emph{regular} locations, as opposed to the home location $L_0$.

\begin{figure}[bt!]
    \centering
    \includegraphics[page=3,width=\linewidth]{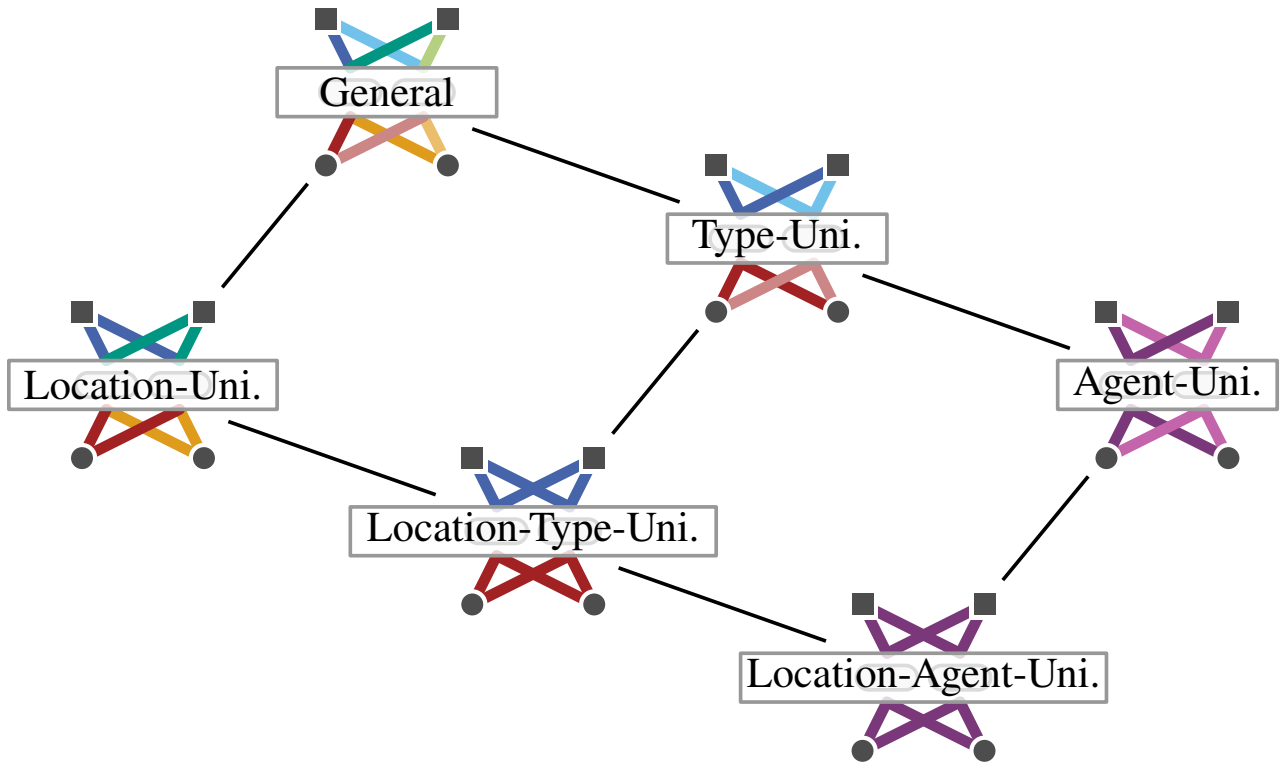}
    \caption{The lattice of cost-structure variants, ordered by specialization     (higher $=$ more general). Going down-left collapses the location dependence     (location-uniform); going down-right collapses the agent dependence     (type-uniform, then agent-uniform). Every variant is supported by a sketch showing two baker (squares) and two millers (circles) choosing between two locations (behind the variant name). Edge colors provide an additional visual encoding of cost equalities, which are also specified by the variant labels.}
    \label{fig:variants}
\end{figure}

We isolate two independent axes. Along the \emph{location} axis, the costs are \emph{location-uniform} if for every agent $a$ the value $\cost_a(L)$ is the same for all regular locations $L \in \{L_1,\ldots,L_{\numLocations-1}\}$. Along the \emph{agent} axis, the costs are \emph{type-uniform} if any two agents of the same type incur the same cost at every location, i.e., $\cost_a(L) = \cost_{a'}(L)$ whenever $a,a'$ are both bakers or both millers; they are \emph{agent-uniform} if $\cost_a(L) = \cost_{a'}(L)$ for \emph{all} agents $a,a'$.
Combining the two axes yields six variants forming the lattice depicted in \Cref{fig:variants}, ordered by specialization: an edge connects a variant to a strictly more restricted one directly below it.
Listed from the most to the least general variant, these are:

\begin{description}
  \item[General (G)] the costs $\cost_a(L)$ are arbitrary.
  \item[Location-Uniform (LU)] location-uniform costs, i.e., each agent $a$ has a single regular-location cost $\cost_a$ that may vary between agents.
  \item[Type-Uniform (TU)] type-uniform costs that may vary between regular locations.
  \item[Agent-Uniform (AU)] agent-uniform costs that may vary between regular locations, i.e., a single cost $\cost(L)$ per location, shared by all agents.
  \item[Location-Type-Uniform (LTU)] costs that are both location-uniform and type-uniform, i.e., a single regular-location cost per type.
  \item[Location-Agent-Uniform (LAU)] costs that are both location-uniform and agent-uniform, i.e., a single fixed cost $\cost$ shared by all agents on all regular locations.
\end{description}

\paragraph{Strategic Behavior and Solution Concepts.}
We assume that our agents are strategic and can change their location if doing so improves their utility. Given a profile~$\profile$, we denote by $(\action_a^\prime,\profile_{-a})$ the profile $\profile^\prime$ resulting from $\profile$ by changing the location of agent $a$ from $\action_a$ to $\action_a^\prime$. 
An \emph{improving move} of an agent $a\in\agents$ is a change from location $\action_a$ to a location $\action_a^\prime$ such that $\util_a(\action_a^\prime,\profile_{-a}) > \util_a(\profile)$, where we write $\util_a(\action_a^\prime,\profile_{-a})$ instead of $\util_a((\action_a^\prime,\profile_{-a}))$. 
A sequence of profiles $\profile^1,\profile^2,\ldots$ is called an \emph{improvement path} if for each $j$ there is an agent $a \in \agents$ and an improving move from $\action^j_a$ to $\action_a^\prime$ in $\profile^j$ with $\profile^{j+1} = (\action_a^\prime,\profile^j_{-a})$.
A location $\action_a$ is a \emph{best response} of agent $a$ to a partial profile~$\profile_{-a}$ if $\util_a(\action_a,\profile_{-a}) \geq \util_a(\action_a^\prime,\profile_{-a})$ for every location $\action_a^\prime\in\locations$. A profile $\profile$ is a \emph{pure Nash equilibrium} (PNE), if $\action_a$ is a best response to $\profile_{-a}$ for every $a\in\agents$.

\begin{example}
   Continuing with \Cref{ex:running}, 
   we consider the deviation of baker $b_1$ 
   joining the others at $L_1$, yielding $\profile' = (\action_{b_1}', \profile_{-b_1}) = (L_1, L_1, L_1, L_1)$. 
   This is an improving move for $b_1$, increasing his utility from $\util_{b_1}(\profile) = -\cost_{b_1}(L_0) = 0$ to
    \begin{equation*}
        \util_{b_1}(\profile')
        = \frac{\millersCount_{L_1}(\profile')}{\bakersCount_{L_1}(\profile')} - \cost_{b_1}(L_1)
        = \nicefrac{1}{3} - \nicefrac{1}{10} = \nicefrac{7}{30} \approx 0.23\,.
    \end{equation*}
    The utilities of all other bakers are the same. The utility of the single miller $m_1$ is 
    \begin{align*}
        \util_{m_1}(\profile')
            &= \frac{\bakersCount_{L_1}(\profile')}{\millersCount_{L_1}(\profile')} - \cost_{m_1}(L_1)
            = \nicefrac{3}{1} - \nicefrac{1}{10} = 2.9.
    \end{align*}
    The profile $\profile'$ is a pure Nash equilibrium. As $\locations = \{L_0, L_1\}$, the only alternative to $L_1$ for any agent is home, where its utility would be $0$; this is below the utility each agent obtains at $L_1$. Hence, no agent has an improving move, so $\profile'$ is a pure Nash equilibrium.
\end{example}

The quality of equilibria is measured by the Price of Anarchy (PoA) and the Price of Stability (PoS)~\cite{KoutsoupiasWorstcaseEquilibria2009,AnshelevichPriceStabilityNetwork2008}. Let $\mathcal{G}$ be a set of game instances and $\EQ$ the set of pure Nash equilibria. Then the PoA (PoS) is defined to be the ratio\footnote{We denote $\frac00 = 1$ and $\frac{x}{0} = \infty$ for $x\ne0$} between the utility of the worst (best) equilibrium and the optimum welfare over all instances of $\mathcal{G}$, i.e.,
\begin{align*}
    \PoA(\mathcal{G}) \coloneqq \sup_{\mathcal{I} \in \mathcal{G}}\sup_{\profile\in \EQ(\mathcal{I})}\frac{\OPT(\mathcal{I})}{\SW(\profile)},\\
    \PoS(\mathcal{G}) \coloneqq \sup_{\mathcal{I} \in \mathcal{G}}\inf_{\profile \in \EQ(\mathcal{I})}\frac{\OPT(\mathcal{I})}{\SW(\profile)},
\end{align*}
where $\SW(\profile) = \sum_{a \in \agents} u_a(\profile)$ denotes the total \emph{social welfare} of a profile and $\OPT(\mathcal{I}) = \sup_{\profile} \SW(\profile)$ denotes the welfare of an optimal profile.

One way to prove that a game admits a PNE is by showing that there is a \emph{generalized ordinal potential function} $\phi$ that maps each profile $\profile$ to a real number such that for every profile $\profile$ and every move from $\action_a$ to $\action_a^\prime$ of any agent $a\in\agents$ it holds that
\begin{equation*}
    \util_a(\action_a^\prime,\profile_{-a}) > \util_a(\profile) \implies \phi( \action_a^\prime, \profile_{-a} ) > \phi( \profile )\,.
\end{equation*}
In other words, the value of $\phi$ increases with every improving move. It is known~\cite{MondererS1996} that a finite game admits a generalized ordinal potential function if and only if it has \emph{finite improvement property} (FIP), that is, if every improvement path is of finite length.

\section{Equilibrium Existence}

We call a PNE \emph{trivial} if all agents stay at home, and \emph{non-trivial} otherwise, i.e., if at least one agent selects a regular location. 
We observe that a \emph{trivial equilibrium} always exists.

\begin{restatable}{observation}{obstrivialPNE}
    \label{obs:trivialPNE}
    For any BMG, the all-home profile is a trivial pure Nash equilibrium; in particular, every BMG admits a pure Nash equilibrium.
\end{restatable}

We now turn to non-trivial equilibria. First, we show that, if there is a non-trivial equilibrium, we can construct one using only one location.
\begin{restatable}{lemma}{lemNEreducibleToOneActiveLocation}\label{lem:NEReducibleToOneActiveLocation}
    For any BMG that admits a non-trivial equilibrium, there are a regular location $\location$ and numbers $x,y \in \N_0$, with $x + y \geq 1$, such that the profile assigning the $x$ bakers and the $y$ millers with smallest participation cost at $\location$ to location~$\location$, and every other agent to home, is a non-trivial equilibrium; in particular, there is a non-trivial equilibrium with exactly one active location.
\end{restatable}

The idea is to choose a location and iteratively add agents with lowest participation cost at this location until no agent wants to move there. Adding such an agent does not destabilize the agents already present at the location:

\begin{restatable}{observation}{obsaddingWorseAgent}\label{obs:addingWorseAgentsDoesNotDestabilize}
    Let $\profile$ be a profile of a BMG in which $\location$ is the only active location and no agent at $\location$ has an improving move, and let $a$ be an agent at home whose participation cost at $\location$ is at least as high as that of every agent of its type present at $\location$.
    Then, if joining $\location$ is an improving move for $a$, after this move still no agent at $\location$ has an improving move.
\end{restatable}
Now we are ready to show the following.

\begin{restatable}{theorem}{thmnontrivialeqpoly}
\label{thm:nontrivialeqpoly}
    For any BMG, one can decide in time $\Oh{\numAgents\numLocations\log\numAgents}$ whether a non-trivial pure Nash equilibrium exists and, if so, compute one.
\end{restatable}

\begin{proofsketch}
By \Cref{lem:NEReducibleToOneActiveLocation} a non-trivial PNE exists if and only if some \emph{prefix profile} $\profile(\location,x,y)$, i.e., the $x$ cheapest bakers and $y$ cheapest millers at one location $\location$, everyone else at home, is a PNE. Such a profile is a PNE if and only if the most expensive present agent of each type weakly prefers $\location$ to home and the cheapest absent one does not want to join, both checkable in $\Oh{1}$ from the costs sorted at $\location$. For fixed $y$, the baker conditions are equivalent to $\mathrm{lo}(y)\le x\le\mathrm{hi}(y)$ with both thresholds non-decreasing in $y$, and the miller conditions to $y\cdot p_{m_y}\le x\le (y+1)\cdot p_{m_{y+1}}$, so a forward-pointer sweep over $y$ tests all pairs at $\location$ in $\Oh{\numAgents}$. Sorting agents for $\numLocations$ locations dominates, giving $\Oh{\numAgents\numLocations\log\numAgents}$ overall.
\end{proofsketch}

The same algorithm finds a PNE with strictly positive welfare whenever one exists: each agent added in \Cref{lem:NEReducibleToOneActiveLocation} has positive utility while all others keep non-negative utility (\Cref{obs:addingWorseAgentsDoesNotDestabilize}).

While deciding the existence of \emph{some} non-trivial equilibrium is 
tractable, the picture changes once we require a more meaningful equilibrium, namely one that maximizes welfare.

\begin{restatable}{theorem}{thmopteqnphard}
\label{thm:opteq-nphard}
    Computing a social-welfare-maximal pure Nash equilibrium of a BMG with
    participation costs is \NPh, even if only two distinct cost values occur.
\end{restatable}

\section{Game Dynamics}
The previous section established that pure Nash equilibria always exist. It is
less clear whether self-interested agents can \emph{reach} one on their own: Does the game have the \emph{finite improvement
property} (FIP) or does it  
admit an \emph{improving response cycle} (IRC), along which agents can move
forever.

The two cost axes of \Cref{fig:variants} separate these regimes: As long
as costs are location-uniform, improving response dynamics always converge. As
soon as two locations may charge different costs for a single agent, convergence can fail: already
the agent-uniform variant admits an instance with an IRC. Our hardness direction
encodes the improving moves as a system of linear inequalities and invokes
Gordan's lemma (\Cref{lemma:gordan}) to turn infeasibility into an explicit cycle.

Starting with the positive result. When agents pay the same cost at every regular location lets every improving response dynamic converge by a potential-function argument.

\begin{restatable}{theorem}{thmLUFIP}
\label{thm:lu-fip}
    LU instances satisfy the FIP. In particular, every improving response dynamics converge after $\Oh{\numAgents^4\log\numAgents}$ moves in LU instances, independently of the costs.
\end{restatable}
\begin{proofsketch}
    We extend the potential function 
    $$\Phi(\profile)=
\sum_{\location\in\locations\setminus\{\location_0\}}\log\binom{\numBakers_\location(\profile)+\numMillers_L(\profile)}{\numBakers_L(\profile)}$$
for the original Bakers and Millers Game without participation costs (see Theorems 3.1 and 4.1 of \citet{entropypotential26}).

We show that the function
    $$\Phi^\prime(\profile)\coloneqq\Phi(\profile)
 -\sum_{a \in \agents_{-0}(\profile)}\log(1+p_a)$$
is a generalized ordinal potential function for LU-BMGs, where $p_a$ is the common cost for a regular location of an agent $a \in \agents$, and $\agents_{-0}(\profile)$ is the set of agents that are not in a home location in strategy profile $\profile$.

With $p_a$ being the same cost at every location (for one agent $a$), an improving move only depends on comparing the ratios of agent numbers. With this, we can utilize the same proof technique as in Theorem 2 of \citet{entropypotential26}.
\end{proofsketch}

To complement the results on location-uniform costs, we show that the FIP does not hold as soon as locations are allowed to charge different costs independent of one another. For this, we give a AU-BMG instance with only two possible agent-uniform costs that admits an IRC.

\begin{lemma}\label{lem:AU-IRC}
    There is an AU-BMG instance that admits an IRC where every location charges an agent-uniform cost of either $0$ or $\nicefrac{37}{170}$. No regular location in this IRC ever has more than $32$ bakers or millers.
\end{lemma}
The rest of this section proves \Cref{lem:AU-IRC} and, in doing so, develops a
reusable technique for establishing IRCs. The argument proceeds in three steps.
First, we show that searching for an IRC can be decoupled from the identity of
individual agents and locations: an IRC exists if and only if there is a
\emph{cyclic family of improving move templates}, that is, a multiset of
state-to-state moves in which every location state is produced exactly as often
as it is consumed (\Cref{lemma:irc2imtf}). Second, since cyclicity is a purely
linear condition on the template multiplicities, Gordan's Theorem of Alternatives
(\Cref{lemma:gordan}) recasts the existence of such a family as the feasibility of
a homogeneous linear system $A_\varphi^\top \lambda = 0$, $\lambda \geq 0$
(\Cref{obs:core-multiplicity}); its infeasibility instead yields a potential
function that rules out any IRC. Third, we fix a small parameter set
$\varphi$ (bounding the admissible location costs and the number of agents per
location) and exhibit a non-negative solution, which certifies the IRC claimed in
\Cref{lem:AU-IRC}. The explicit cycle, being far too large to reproduce here, is
provided in \Cref{tab:IMTF-Cycle} in the appendix; verifying it reduces to checking in exact rational arithmetic that (i) every template is a strict improving move, (ii) all states are valid and within the bounds, (iii) all multiplicities are positive integers, and (iv) every location state is needed as often as it is produced.

In the following, we formalize this idea and prove that the concept of an IRC is indeed equivalent to such a set of improving moves, which we call \emph{IMT family} (see \Cref{def:imtf}).

Let $\Gamma = (\bakers,\millers,\locations,\cost)$ be a TU-BMG.
For every location $\location \in \locations$, we define $(p_\location,\numBakers_\location,\numMillers_\location)$ as the \emph{location state} of location $\location$. 
This suffices to describe a location as the costs $p_\location=(p_\location^\bakers,p_\location^\millers)$ for bakers ($p_\location^\bakers$) and millers ($p_\location^\millers$) as well as the number of bakers $\numBakers_\location$ and the number of millers $\numMillers_\location$ in this location $\location$ are the only numbers the utilities of a TU-BMG depend on. 
The state of the home location of bakers and millers is denoted as $H_B$ and $H_M$, respectively, and the set of all location states that are possible in a game $\Gamma$ is denoted as $\mathcal{LS}_\Gamma$. With a slight abuse of notation, we interpret $p_\location$ as a single number for AU-BMGs.

An \emph{improving move template (IMT)} for some type $\mathcal{T} \in \{\bakers,\millers\}$ is a pair of location states $(s,t) \in (\mathcal{LS}_\Gamma)^2$ such that a $\mathcal{T}$-agent has a strictly higher utility if it is part of a location with state $t$ than if it was part of a location with state~$s$.
Note that every improving move that instantiates an IMT $(s,t)$ \emph{needs} some locations of specific states to be executed and also \emph{produces} some new location states. These states are the same for all instantiations of the same IMT. In particular
\begin{itemize}
    \item if $s$ is a home state and $t=(\cost_t,b_t,m_t)$, a baker-IMT needs the state $(\cost_t,b_t-1,m_t)$ and produces the state $t$, and a miller-IMT needs the state $(\cost_t,b_t,m_t-1)$ and produces $t$,
    \item if $t$ is a home state and $s=(\cost_s,b_s,m_s)$, a baker-IMT needs $s$ and produces the state $(\cost_s,b_s-1,m_s)$, and a miller-IMT needs state $s$ and produces $(\cost_s,b_s,m_s-1)$,
    \item if $(s,t) = ((\cost_s,b_s,m_s),(\cost_t,b_t,m_t))$, a baker-IMT needs the states $s$ and $(\cost_t,b_t-1,m_t)$ and produces $t$ and $(\cost_s,b_s-1,m_s)$, and a miller-IMT needs the states $s$ and $(\cost_t,b_t,m_t-1)$ and produces $t$ and $(\cost_s,b_s,m_s-1)$.
\end{itemize}

\begin{definition}\label{def:imtf}
    An \emph{IMT family} (or \emph{IMTF}) $\IMTF$ is a set of $3$-tuples $((s,t),\mathcal{T},Q)$, where $(s,t)$ is an improving move template for type $\mathcal{T}$ and $Q \in \N$ is the multiplicity of this move template. We call an IMT family \emph{cyclic}, if every location state is as often as needed as it is produced among the IMTF, when every move template $((s,t),\mathcal{T},Q) \in \IMTF$ is executed $Q$ times.
\end{definition}

Having the basic notation of location states and improving move templates (IMTs) settled, we now show in \Cref{lemma:irc2imtf} that in TU-BMG instance IRCs and cyclic IMTFs can be transformed into another.

\begin{restatable}{lemma}{lemmairctoimtf}
\label{lemma:irc2imtf}
    For every IRC $\IRC$, there is a cyclic IMT family $\IMTF$ that uses the same set of IMTs as $\IRC$. 
    On the other hand, for every cyclic IMT family $\IMTF$, there is a game instance with an IRC that uses exactly the IMTs in~$\IMTF$ where every location is used in exactly one IMT.
\end{restatable}
\begin{proofsketch}
For an IRC, type-uniformity makes the identity of
agents and locations irrelevant: a location matters only through its state
$(p,\numBakers,\numMillers)$, so recording each move as a template
$((s,t),\mathcal{T},Q)$ yields an IMT family.
This family is additionally cyclic as it returns to
its start and thus produces every state as often as it consumes it. Conversely, a
cyclic family fixes which moves occur and how often, but not their order or the
concrete agents and locations. Giving every template its own two locations and
replaying a fixed order returns the instance to its initial profile -- cyclicity
preserves the multiset of states, inducing permutations of locations and then
agents that close after finitely many passes. 
\end{proofsketch}

Given \Cref{lemma:irc2imtf}, one only has to verify that the IMTF for the AU-BMG instance from \Cref{lem:AU-IRC} is cyclic, i.e., if all location states are in total as often needed as produced by the IMTs. 
To illustrate how the transformation, described in \Cref{lemma:irc2imtf}, works, we give a small IRC for the more general TU-BMG and its corresponding cyclic IMTF in \Cref{expl:irc2imtf}.

Interestingly, the IRC from \Cref{expl:irc2imtf} can be transformed into an IRC that does not use any home location. 
This is because both home locations are as often needed as produced. 
Thus, an instance of an IMT moving to a home location and a matching IMT instance moving away from this home location can be combined into one IMT instance that skips the home location. 
This idea is captured in the following \Cref{cor:without-home}.

\begin{restatable}{corollary}{corwithouthome}
\label{cor:without-home}
    If there is an IRC $\IRC$ for a TU-BMG $\Gamma$ that uses the home locations, then there is also an IRC $\IRC^\prime$ with the same set of regular location states that does not use the home locations.
\end{restatable}

In the following, we describe a technique how \Cref{lemma:irc2imtf} can be utilized to reduce the search space of AU-BMG instances that admit an IRC. 
Instead of guessing an instance with all its locations and parameters, we only guess a small set of parameters $\varphi$ consisting of the set of possible location costs $P$ as well as the maximum number of bakers $B$ and the maximum number of millers $M$ in a location during a potential IRC. 
In the IRC from \Cref{lem:AU-IRC}, these values are $P=\left\lbrace0,\frac{37}{170}\right\rbrace$, $B=32$ and $M=32$.
Under these constraints, there are only $2178=|P|\cdot (B+1)\cdot (M+1)$ different location states that we denote with $\mathcal{LS}_\varphi$.
Note that, due to \Cref{cor:without-home}, we do not need to consider home locations here.
Given such a guessed set of parameters $\varphi=(P,B,M)$, we construct a matrix $A_\varphi$ (encoding all possible location states under the given constraints and all IMTs among them) and check a linear system of equations for feasibility to verify if there is an IRC that only uses location states in $\mathcal{LS}_\varphi$.
Every row of this matrix $A_\varphi$ is an integer vector $\mathbf{a} \in \mathbb{Z}^{2178}$ encoding one possible IMT among $\mathcal{LS}_\varphi$. 
Let $s, t \in \mathcal{LS}_\varphi$ be the two location states that are needed, and $s^\prime, t^\prime \in \mathcal{LS}_\varphi$ the two states that are produced by the IMT.
To construct the vector $\mathbf{a}$ for the given IMT, start with an all zero vector, decrement $a_s$ and $a_t$ by $1$, and increment $a_{s^\prime}$ and $a_{t^\prime}$ by~$1$.
Note that, by this construction, all entries of $A_\varphi$ are in $\{-2,-1,0,1,2\}$. With this, we make the following observation.

\begin{restatable}{observation}{obscoremultiplicity}
\label{obs:core-multiplicity}
    Let $\varphi = (P,B,M)$. Then, $A_\varphi^\top\lambda = 0$ has a non-zero solution $\lambda \geq 0$ if and only if there is an AU-BMG instance with location costs in $P$ that admits an IRC that only uses location states in $\mathcal{LS}_\varphi$.
\end{restatable}

In short, \Cref{obs:core-multiplicity} states that every non-negative integer solution $\lambda$ of $A_\varphi^\top\lambda = 0$ represents the multiplicities of all IMTs in a cyclic IMTF. 
It is well known that the existence of an IRC is equivalent to the non-existence of a potential function for this instance.
Using matrix $A_\varphi$, there is an algebraic interpretation of this statement known as Gordan's Lemma or Gordan's Theorem of Alternatives \cite{gordan1873}.

\begin{lemma}[Gordan's Lemma]\label{lemma:gordan}
    Given a matrix $A$, exactly one of the following alternatives is true: 
    \begin{itemize}
        \item there exists $\lambda \geq 0$, $\lambda \neq 0$ with $A^\top \lambda = 0$, 
        \item there exists $F$ with $A\cdot F > 0$.
    \end{itemize}
\end{lemma}

Applied to the matrix $A_\varphi$, the second alternative in \Cref{lemma:gordan} says, that there is a value $F_i$ for every location state $i$ such that every improving move induces a strictly positive total change. In other words, given a AU-BMG $\Gamma = (\bakers,\millers,\locations,\cost)$, $\Phi(\profile) = \sum_{\location \in L}F_{LS(\profile, \location)}$ is a potential function among the IMTs considered in matrix $A_\varphi$.
Note that a potential function for a subset of improving moves does not imply the existence of a global potential function.

It remains to instantiate the method. Fixing
$\varphi = (\{0,\nicefrac{37}{170}\},\,32,\,32)$, the system
$A_\varphi^\top \lambda = 0$, $\lambda \geq 0$ admits a non-zero solution, which we
computed and verified explicitly; the corresponding move templates and their
multiplicities are listed in \Cref{tab:IMTF-Cycle} in the appendix. 
By \Cref{obs:core-multiplicity} this yields an AU-BMG instance with an IRC using only
location states with costs in $\{0,\nicefrac{37}{170}\}$ and at most $32$ agents of
each type per location, proving \Cref{lem:AU-IRC}.

\begin{corollary}\label{cor:fip-dichotomy}
    A BMG variant satisfies the FIP if and only if its costs are location-uniform.
    That is, \probName{LU}, \probName{LTU}, and \probName{LAU} instances always
    converge, whereas \probName{TU}, \probName{AU}, and \probName{G} instances may
    admit an IRC.
\end{corollary}
\begin{proof}
    Since \probName{LTU} and \probName{LAU} are special cases of \probName{LU},
    \Cref{thm:lu-fip} gives them the FIP. Conversely, the instance of
    \Cref{lem:AU-IRC} is agent-uniform, hence also type-uniform and general, so it
    witnesses an IRC in \probName{AU}, \probName{TU}, and \probName{G}.
\end{proof}

\section{Optima and Quality of Equilibria}
\label{sec:quality}
We call locations that include agents of both types \emph{mixed}.

\begin{restatable}{observation}{locationwelfare}
\label{obs:locationwelfare}
Let $\location$ be a mixed location, and let $\bakers_\location$ and $\millers_\location$ be the set of bakers and millers in this location, respectively. Then the sum of all utilities over $\bakers_\location \cup \millers_\location$ is
$$
    \bakersCount_\location+\millersCount_\location
    -\sum_{b \in \bakers_\location}\cost_b(\location)
    -\sum_{m \in \millers_\location}\cost_m(\location).
$$
\end{restatable}

\noindent
In particular, every one-type regular location contributes only non-positive welfare.
Further, if the total participation cost exceeds the number of bakers and millers in every mixed location, the optimum social welfare is zero.
A sufficient condition for this is given in the following \Cref{obs:zeroWelfareOpt}.

\begin{observation}
\label{obs:zeroWelfareOpt}
If every regular-location has participation cost at least~$1$, then the optimal social welfare is zero.
\end{observation}

\subsection{Quality of Equilibria}
The all-home profile is a PNE of welfare zero in every instance. 
Thus, whenever the optimum has positive welfare, the PoA is infinite.
Even when considering only PNEs with non-zero social welfare, the PoA is in $\Omega(n)$. 
This is implied by \Cref{thm:poslowerbound}, which gives an instance where even the best PNE is linearly worse than the optimum.

\begin{restatable}{theorem}{poslowerbound}
\label{thm:poslowerbound}
    For BMGs the PoS is at least $\nicefrac{\numAgents}{2}$, even for games with LAU participation costs.
\end{restatable}

\Cref{thm:poslowerbound} shows a lower bound on the PoS for all cost classes. 
In the remainder of this subsection, we show that this bound is indeed tight for a large subclass of LAU instances. 
On the other hand, we show that as soon as costs may be type-dependent, the PoS becomes unbounded.
As these worst-case examples are highly unbalanced, we state some more fine-grained results on PNE quality for LAU and LTU instances.

\paragraph{Location-Agent-Uniform.}
For LAU games, there is a matching upper bound implied by the following technical \Cref{lemma:LAUPoS}.
This Lemma also gives a fine-grained analysis of the maximum social welfare of PNEs in LAU games depending on the number of bakers, millers and the common cost~$\cost$.
The matching upper bound on the PoS is deduced in the subsequent \Cref{cor:LAUPoS}.

\begin{restatable}{lemma}{lemmaLAUPoS}
\label{lemma:LAUPoS}
For every LAU instance with $0<\cost<1$ and, wlog $\numBakers\geq\numMillers$ the maximum social welfare of a PNE is
    $$\textstyle(x^*+\numMillers)(1-\cost)\;\;\;\text{with}\;\;\; x^*=\min\left\{\numBakers,
         \left\lfloor\frac{\numMillers}{\cost}\right\rfloor\right\}.$$
\end{restatable}

\begin{restatable}{corollary}{corLAUPoS}
\label{cor:LAUPoS}
Consider the class of LAU instances with a positive optimum and $p < 1$. Then, 
\begin{enumerate}[leftmargin=30pt]
    \item[(1)] the PoS is exactly $\nicefrac{n}{2}$, but
    \item[(2)] there is a socially optimal PNE if $\numBakers=\numMillers$.
\end{enumerate}
\end{restatable}

\paragraph{Agent-Uniform.}
Part (1) of \Cref{cor:LAUPoS} can 
be generalized to instances where locations may charge  own agent-uniform costs. 
For this, note that \Cref{obs:locationwelfare} implies that the optimal social welfare of instances with a positive social optimum and at least one location with a cost strictly smaller than $1$ is $n(1-\cost^*)$, where $\cost^*=\min_{\location\neq L_0}\cost(\location)<1$ is the smallest cost over all regular locations.

\begin{restatable}{theorem}{thmAUQuality}
\label{thm:AUQuality}
Over $\numAgents$-agent AU instances with positive optimum, the PoS is exactly $\numAgents/2$.
\end{restatable}

\paragraph{Location-Type-Uniform.}
So far, we know that the PoS is linear in the number of agents (see \Cref{thm:poslowerbound}). 
In \Cref{thm:LTUInfinitePoS}, we even show that the PoS is unbounded as soon as one location may charge different costs for bakers and millers.

\begin{restatable}{theorem}{thmLTUInfinitePoS}
\label{thm:LTUInfinitePoS}
The PoS is unbounded for LTU games (and thus also for LU, TU, and General games), even when $\numBakers=\numMillers=1$ and $\numLocations=2$ (one regular location).
\end{restatable}

The negative examples above use either a strongly unbalanced population or a large participation cost.

\subsection{Computing Socially Optimal Profiles}

The welfare identity from \Cref{obs:locationwelfare} also yields simple optimization algorithms for our structured cost classes. 
In this section, we give efficient algorithms for computing optima for LU and TU games and all of their subclasses.

\paragraph{Location-Uniform.}
For LU games, we give a linear time algorithm for computing an optimum in \Cref{thm:LUOPT}. 
As a useful insight, we prove that it is enough to consider only profiles with at most one mixed active location. The rest of the proof is a small case distinction depending on the number of bakers and millers with a location cost smaller than $1$.

\begin{restatable}{theorem}{thmLUOPT}
\label{thm:LUOPT}
A social optimum in LU games can be computed in $\Oh{\numAgents}$ time.
\end{restatable}

\paragraph{Agent- and Type-Uniform.}
For TU instances, we give an $\Oh{|\locations|}$ algorithm for computing the optimum. 
This also works for AU by inclusion.
For this, we use the fact that, in every TU instance, there is an optimum using at most two mixed regular locations.

\begin{restatable}{theorem}{thmTUOptimalWelfare}
\label{thm:TUOptimalWelfare}
A social-welfare-optimal profile of a TU instance can be computed in
$\Oh{|\locations|}$ time.
\end{restatable}

\section{Conclusions}

We augmented the Bakers and Millers Game with individual participation costs and
an outside option, and found that the structure of the costs  governs the
game's behavior. 
Our
certificate-to-cycle technique, which reduces the search for such cycles to the
feasibility of a linear system and reconstructs an explicit cycle from any
solution, may be of independent interest for other dynamics.

Our two extensions play different roles. A free home alone only adds the  
all-home equilibrium, since without costs agents always prefer a location with opposite-type agents. Costs without a home option leave the dynamics  
intact: the potential of \Cref{thm:lu-fip} still applies, and the IRC of \Cref{lem:AU-IRC} never uses home (cf.\ \Cref{cor:without-home}); some constructions can be adapted by a private free location per agent, whereas, e.g., for \Cref{thm:nontrivialeqpoly} and the PoS lower bounds this is unclear.

Several directions remain. Deciding whether there is a PNE in which no agent stays at home is open. Imposing costs on the home location would remove the
trivial equilibrium and may
change the computational landscape. Coordinated deviations, i.e., a baker and a
miller jointly opening a location, could circumvent the outside option and
improve the PoS,  
although the linear lower bound 
would persist. Also, alternative welfare notions, such as
egalitarian welfare, or stronger stability concepts, such as the core or Pareto optimality, may bring optima and
equilibria closer together.

\section*{Acknowledgments}

This work was partially supported by the European Union under the project Robotics and advanced industrial production (reg.~no.~CZ.02.01.01/00/22\_008/0004590), by the National Science Centre, Poland, UMO-2025/58/A/ST6/00371, and (partially) funded by the HPI Research School on Foundations of AI (FAI).
For the purpose of Open Access, the authors have applied a CC-BY public copyright license to any Author Accepted Manuscript (AAM) version arising from this submission.

During the preparation of this manuscript, the authors used ChatGPT as an interactive assistant. The tool was used for brainstorming and stress-testing ideas, as well as exploring candidate potential functions and small examples. In particular, the novel certificate-to-cycle technique was developed with AI assistance, but completely reworked, shortened and simplified by the authors. 
All mathematical statements, proofs, examples, citations, and final text were checked, edited, and
approved by the authors, who take full responsibility for the content and attribution of the paper.

\bibliography{references}

\clearpage
\section*{Appendix}
\section*{Missing Proofs from Section 3 - Equilibrium Existence}

\obstrivialPNE*
\begin{proof}
    Consider the all-home profile and any agent $a$ deviating to a regular location $\location$. There, agent~$a$ is the only agent of its own type and faces no opposite-type agents, so the deviation yields utility $\nicefrac{0}{1} - \cost_a(\location) \leq 0$, which is not better than agent~$a$'s current utility. Hence, no agent has an improving move in this situation.
\end{proof}

\obsaddingWorseAgent*
\begin{proof}
To see this, observe that $a$ joining only increases the number of agents of
$a$'s own type at $\location$. Every agent of the opposite type therefore faces a
larger ratio and gains utility; as its utility was at least the home utility of $0$
before, it is now strictly positive, so neither home nor any empty location---which
yields utility at most $0$---is an improving deviation. Every agent of the same type as $a$
now shares $\location$ with one more same-type agent and loses a little utility,
but since its participation cost at $\location$ is no higher than $a$'s, it
retains at least as much utility as $a$ itself. As $a$'s move into $\location$ is
improving, this utility exceeds the home utility of $0$, so these
agents remain stable too.
\end{proof}

\lemNEreducibleToOneActiveLocation*
\begin{proof}
    Let $\profile^*$ be a non-trivial equilibrium and $\location$ one of its active locations.
    We sort all bakers and millers ascendingly by their participation cost for $\location$ (ties broken arbitrarily but fixed), and denote the sorting by $b_1,\dots,b_{\numBakers}$ and $m_1,\dots,m_{\numMillers}$.
    We start by reassigning all agents outside of $\location$ to home.
    The agents at $\location$ still have no improving move: as $\profile^*$ is an equilibrium, each of them weakly prefers $\location$ over home, and every other regular location is now empty, so moving there alone yields utility at most $0$.
    
    Let there be $b$ bakers and $m$ millers at $\location$ at the moment.
    If we replace the bakers at $\location$ by $b_1,\dots,b_b$ and the millers by $m_1,\dots,m_m$, the ratios at $\location$ do not change while the cost paid by every agent at $\location$ weakly decreases, so the agents at $\location$ are still stable; the displaced agents sit at home with utility $0$ and can, at worst, wish to return to $\location$.
    We now repeatedly add improving agents along the two cost orderings: whenever, for the current numbers $i$ of bakers and $j$ of millers at $\location$, agent~$b_{i+1}$ or agent~$m_{j+1}$ has an improving move to $\location$, we execute it.
    This rule is exhaustive: if $b_{i+1}$ has no improving move to $\location$, then no baker at home has one, since all of them face the same ratio at $\location$ but pay a participation cost at least as high (and analogously for millers); moreover, moving from home to an empty location is never improving.
    By \Cref{obs:addingWorseAgentsDoesNotDestabilize}, every executed move keeps all agents at $\location$ stable.
    As agents are only ever added and never removed, the process terminates after at most $\numAgents$ steps in an equilibrium that assigns exactly $b_1,\dots,b_x$ and $m_1,\dots,m_y$ to $\location$ for some $x \geq b$ and $y \geq m$; since $\location$ is active in $\profile^*$, we have $x + y \geq b + m \geq 1$.
\end{proof}

\thmnontrivialeqpoly*
\begin{proof}
    By \Cref{lem:NEReducibleToOneActiveLocation}, it suffices to check, for every regular location $\location$, whether some \emph{prefix profile} $\profile(\location,x,y)$ with $x+y\geq 1$ is an equilibrium, where $\profile(\location,x,y)$ assigns the $x$ bakers and $y$ millers with smallest participation cost at $\location$ to location~$\location$ and every other agent to home.
    So fix a regular location $\location$, sort the bakers and millers ascendingly by their participation cost at $\location$, as in \Cref{lem:NEReducibleToOneActiveLocation}, and abbreviate by $p_{b_i}$ and $p_{m_j}$ the participation costs of $b_i$ and $m_j$ at $\location$.
    The profile $\profile(\location,x,y)$ is an equilibrium if and only if
    \begin{enumerate}[label=(\roman*),left=3pt]
        \item\label{cond:stay} $\nicefrac{y}{x} \geq p_{b_x}$ if $x \geq 1$, and $\nicefrac{x}{y} \geq p_{m_y}$ if $y \geq 1$, and
        \item\label{cond:join} $\nicefrac{y}{x+1} \leq p_{b_{x+1}}$ if $x < \numBakers$, and $\nicefrac{x}{y+1} \leq p_{m_{y+1}}$ if $y < \numMillers$.
    \end{enumerate}
    Condition~\ref{cond:stay} states that the most expensive baker and miller at $\location$ weakly prefer $\location$ over home; then so do all cheaper agents at $\location$, and as their utility is hence non-negative, moving alone to an empty location, which yields utility at most $0$, is not improving either. Condition~\ref{cond:join} states that the cheapest baker and miller at home do not want to join $\location$; then no agent at home wants to join, as all of them face the same ratio at $\location$ but pay at least as much, and moving from home to an empty location is never improving.

    Naively, one now checks all $(\numBakers+1)\cdot(\numMillers+1)$ pairs $(x,y)$, each in constant time via Conditions~\ref{cond:stay} and~\ref{cond:join}, resulting in $\Oh{\numBakers\numMillers}$ time per location. We can do better by exploiting monotonicity. For fixed $y$, the baker part of Condition~\ref{cond:stay} is downward closed in $x$ and the baker part of Condition~\ref{cond:join} is upward closed in $x$, so together they are equivalent to $\mathrm{lo}(y) \leq x \leq \mathrm{hi}(y)$ for the two thresholds
    \begin{align*}
        \mathrm{hi}(y) &= \max\{x \in [\numBakers]_0 \mid x = 0 \text{ or } \nicefrac{y}{x} \geq p_{b_x}\}\text{ and}\\
        \mathrm{lo}(y) &= \min\{x \in [\numBakers]_0 \mid x = \numBakers \text{ or } \nicefrac{y}{x+1} \leq p_{b_{x+1}}\}.
    \end{align*}
    The miller parts of Conditions~\ref{cond:stay} and~\ref{cond:join} are equivalent to $y \cdot p_{m_y} \leq x \leq (y+1)\cdot p_{m_{y+1}}$, where the lower bound is dropped for $y = 0$ and the upper bound for $y = \numMillers$. Hence, for fixed $y$, a suitable $x$ exists if and only if the integer interval
    $$[\max(\mathrm{lo}(y), \lceil y \cdot p_{m_y}\rceil), \min(\mathrm{hi}(y), \lfloor (y+1) \cdot p_{m_{y+1}}\rfloor)]$$
    contains some $x$ with $x + y \geq 1$, which can be checked in constant time.
    Both thresholds $\mathrm{hi}(y)$ and $\mathrm{lo}(y)$ are non-decreasing in~$y$, as increasing $y$ relaxes the baker part of Condition~\ref{cond:stay} and tightens the baker part of Condition~\ref{cond:join}. Sweeping $y = 0,\ldots,\numMillers$ while maintaining the two thresholds with forward-only pointers therefore takes $\Oh{\numBakers+\numMillers}$ time per location in total.
    Overall, we spend $\Oh{\numAgents \log \numAgents}$ per location for sorting and $\Oh{\numAgents}$ for the sweep, i.e., $\Oh{\numAgents\numLocations\log\numAgents}$ in total, which is near-linear in the input size $\numAgents\numLocations$. Whenever a feasible pair is found, we output the corresponding equilibrium $\profile(\location,x,y)$.
\end{proof}

\thmopteqnphard*
\begin{proof}
    We reduce from \textsc{Maximum $k$-Coverage}, similar to the reduction in \cite{KrogmannLS2025}: given a universe $U$ of $N$
    items, sets $S=\{T_1,\dots,T_r\}$, and $k\le r$, cover as many items as
    possible with $k$ sets; let $\mathrm{OPT}$ be this maximum and $q:=N+1$.

    \paragraph{Construction.}
    Add a regular location $\location_j$ per set $T_j$ and a home. Each item
    $u\in U$ gives an \emph{item baker} with cost $0$ on
    $\{\location_j:u\in T_j\}$ and $\numAgents$ elsewhere; each $\location_j$
    gets $q$ \emph{dummy bakers} with cost $0$ at $\location_j$ and $\numAgents$
    elsewhere; and we add $k$ millers with cost $0$ everywhere. Only the values
    $0$ and $\numAgents$ occur, and $\numAgents=N+rq+k$. Call a location
    \emph{open} if it hosts a miller.

    \paragraph{Welfare bound.}
    No baker ever pays $\numAgents$: such a location gives utility at most
    $k-\numAgents<0$, below home. So all utilities are ratios and
    \begin{equation}\label{eq:redSW}
        \SW(\profile)=\!\!\sum_{\location:\bakersCount_\location>0}\!\!\millersCount_\location
        \;+\!\!\sum_{\location:\millersCount_\location>0}\!\!\bakersCount_\location .
    \end{equation}
    The first sum is at most $k$ (the number of millers). In the second, each
    open location holds at most its $q$ dummies, for at most $qk$ over the at most $k$ open locations, plus item bakers; an item baker at $\location_j$ has
    $u\in T_j$, so the open locations' item bakers are distinct items of a
    $k$-set union, at most $\mathrm{OPT}$ of them. Hence
    $\SW(\profile)\le k+qk+\mathrm{OPT}$.

    \paragraph{Optimality.}
    Let $S^\ast$ be an optimal cover. Place a miller on each of its $k$
    locations and let the bakers reach an equilibrium given these millers
    (a singleton congestion game, so one exists); move any baker on a
    miller-free location to home, which does not change any utility. Each open location
    then carries its $q$ dummies, so a miller there has utility at least $q$, while
    any deviation gives at most $(q+N)/2<q$ to a shared open location or $0$ to
    an empty one; no miller improves, and no baker does by construction. Every
    item of $\bigcup S^\ast$ has its baker on an open location, so
    $\SW=k+qk+\mathrm{OPT}$, meeting the bound.

    Thus, the maximum equilibrium welfare is $k+qk+\mathrm{OPT}$, and any
    equilibrium reaching it must open $k$ locations covering $\mathrm{OPT}$ many
    items, i.e., an optimal cover. Computing a welfare-maximal equilibrium
    therefore solves \textsc{Maximum $k$-Coverage}.
\end{proof}

\section*{Missing Proofs from Section 4 - Game Dynamics}
\thmLUFIP*
\begin{proof}
We extend the potential function 
    $$\Phi(\profile)=
\sum_{\location\in\locations\setminus\{\location_0\}}\log\binom{\numBakers_\location(\profile)+\numMillers_L(\profile)}{\numBakers_L(\profile)}$$
for the original Bakers-and-Miller game without participation costs (see Theorems 3.1 and 4.1 in \cite{entropypotential26}).

We show that the function
    $$\Phi^\prime(\profile)=\Phi(\profile)
 -\sum_{a \in \agents_{-0}(\profile)}\log(1+p_a)$$
is a generalized ordinal potential function for LU-BMGs, where $p_a$ is the common cost for a regular location of an agent $a \in \agents$, and $\agents_{-0}(\profile)$ is the set of agents that are not in a home location in strategy profile $\profile$.

For that, consider an agent~$a$ (w.l.o.g. a baker) that makes a move from location $s \in \locations$ to location $t \in \locations$. 
Every move can be split into two parts: one where agent $a$ is removed from location $s$ and one where agent $a$ is added to location $t$. 
We first study the potential change in both steps. 
If an agent is removed or added to a home location, the potential does not change. 
Therefore, let $\location \in \locations$ be a regular location and $\profile$ a strategy profile. 
If agent $a$ is added to location $\location$, the change in $\Phi$ is
\begin{align*}
    &\log\binom{\numBakers_\location(\profile){+}1+\numMillers_L(\profile)}{\numBakers_L(\profile){+}1}-\log\binom{\numBakers_\location(\profile)+\numMillers_L(\profile)}{\numBakers_L(\profile)}\\
    =\;& \log\left(\frac{(\numBakers_\location(\profile){+}1+\numMillers_L(\profile))!}{\numMillers_L(\profile)!\cdot (\numBakers_L(\profile){+}1)!} \cdot
    \frac{\numMillers_L(\profile)!\cdot \numBakers_L(\profile)!}{(\numBakers_\location(\profile)+\numMillers_L(\profile))!}\right)\\
    =\;& \log\left(\frac{\numBakers_\location(\profile){+}1+\numMillers_L(\profile)}{\numBakers_L(\profile){+}1}\right) = \log(1+\util_{a,\location}),
\end{align*}
where $\util_{a,\location}=\frac{\numMillers_L(\profile)}{\numBakers_L(\profile)+1}$ is the new gross utility of agent $a$ in location $\location$, i.e., the potential increases by $\log(1+\util_{a,\location})-\log(1+p_a)$.
The same holds if $a$ was a miller.
Similarly, if agent $a$ was removed from a location $L$, the change in $\Phi$ is $-\log(1+\util_{a,\location})$, where $\util_{a,\location}=\frac{\numMillers_L(\profile)}{\numBakers_L(\profile)}$ is the old gross utility of the agent.
Thus the potential \emph{decreases} by $\log(1+\util_{a,\location})-\log(1+p_a)$.

Now consider the move by agent $a$ to be an improving one.
If agent $a$ moved from a home location $s = \location_0$ into a regular location $t$, agent $a$ is simply added to the game from the potential's point of view. As seen above, the potential change is $\log(1+\util_{a,t})-\log(1+p_a)$, which is strictly positive since the new utility $\util_{a,t}-p_a$ of agent $a$ has to be positive in order for agent $a$ to move away from home.
Similarly, if agent $a$ moved to a home location, the potential change is $-\log(1+\util_{a,s})+\log(1+p_a)$, which is strictly positive as the old utility $\util_{a,s}-p_a$ has to be negative for $a$ to jump to a home location.
Finally, if $a$ moved from one regular location to another, the change in $\Phi^\prime$ is the same as the change in $\Phi$, which is $\log(1+\util_{a,t})-\log(1+\util_{a,s})$. This is strictly positive as $\util_{a,t}>\util_{a,s}$ holds for every such improving move where agent $a$ pays the same cost in both regular locations $s$ and $t$, since we are considering an LU instance.
\end{proof}

\begin{example}\label{expl:irc2imtf}
    Consider the following TU-BMG instance with two locations, two bakers, two millers and two kinds of costs: $\nicefrac{3}{5}$ (low) and $\nicefrac{9}{5}$ (high). \Cref{fig:tu-irc} shows an IRC. 
    \begin{figure}[h]
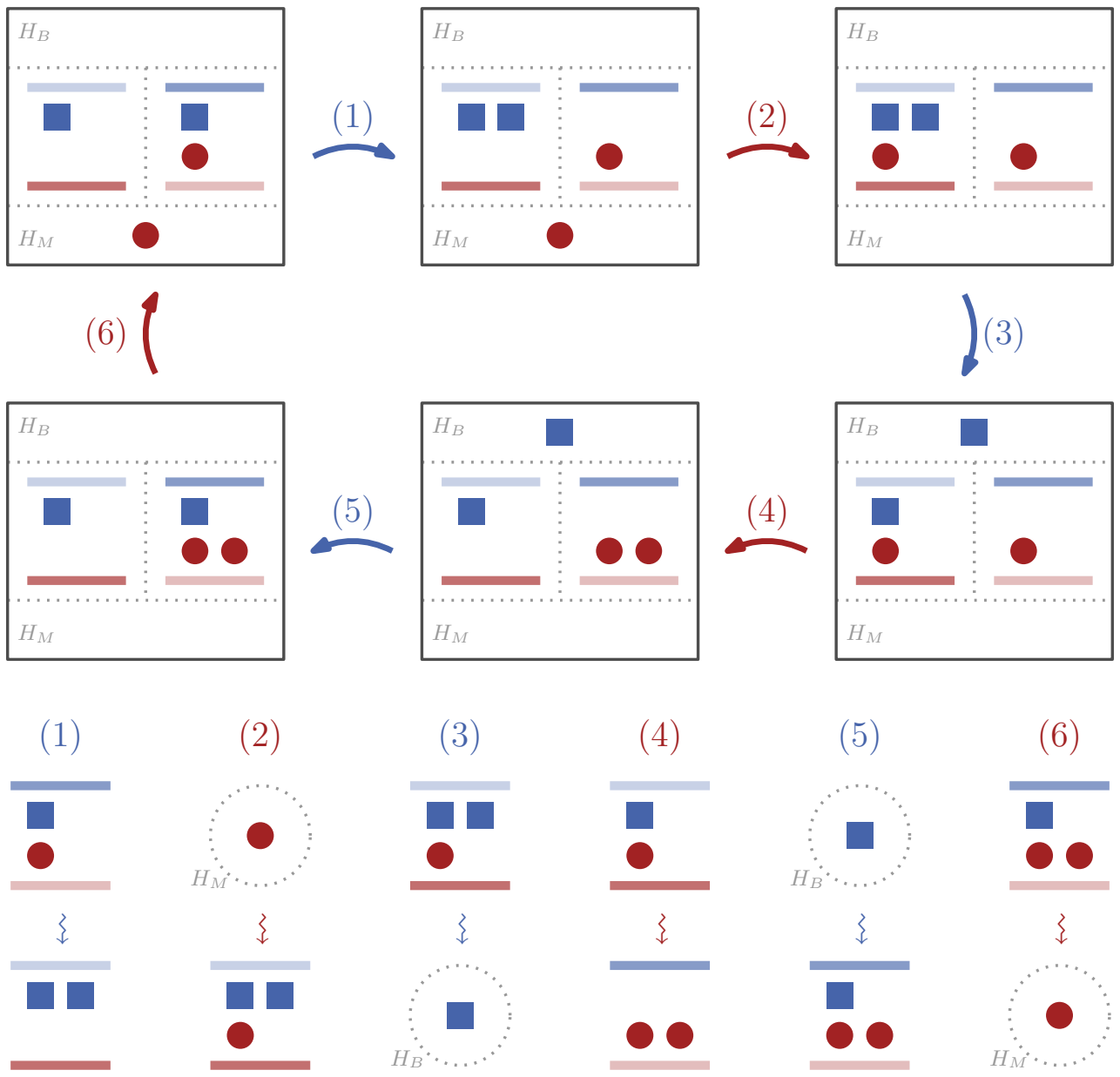

        \centering
        \includegraphics[page=2,width=\linewidth]{TU-IRC.pdf}

        ~
        
        \includegraphics[page=3,width=\linewidth]{TU-IRC.pdf}
        \caption{IRC (top) and corresponding IMTF (below). Red circles are millers, blue squares are bakers. Red and blue lines indicate the costs for millers and bakers respectively. Light color indicates a cost of $\nicefrac35$ for that type, while the more saturated colors indicate a cost of $\nicefrac95$.\label{fig:tu-irc}}
    \end{figure}
    The corresponding IMTF has the following IMTs
    \begin{enumerate}
        \item baker move: $((\nicefrac95,\nicefrac35),1,1) \leadsto ((\nicefrac35,\nicefrac95),2,0)$
        \item miller move: $H_M \leadsto ((\nicefrac35,\nicefrac95),2,1)$
        \item baker move: $((\nicefrac35,\nicefrac95),2,1) \leadsto H_B$
        \item miller move: $((\nicefrac35,\nicefrac95),1,1) \leadsto ((\nicefrac95,\nicefrac35),0,2)$
        \item baker move: $H_B \leadsto ((\nicefrac95,\nicefrac35),1,2)$
        \item miller move: $((\nicefrac95,\nicefrac35),1,2) \leadsto H_M$
    \end{enumerate}
    all having a multiplicity of $1$.
\end{example}

\lemmairctoimtf*

\begin{proof}
We first explain how to transform IRC $\IRC$ into a cyclic IMTF $\IMTF$ ($\Rightarrow$).

Intuition: the set of moves of IRC~$\IRC$ can be translated into an IMTF~$\IMTF$ directly, by creating one template for each move by converting the two locations into location states. (Multiple same moves can be merged into the same template with higher multiplicity, if needed).

We are given an IRC $\IRC=(\vec{s}_1,\ldots,\vec{s}_k)$ of strategy profiles (for TU or AU-BMGs), where $\vec{s}_1=\vec{s}_k$ and two successive profiles $\vec{s}_i, \vec{s}_{i+1}$ differ by one agent performing an improving move.
We create an IMTF $\IMTF$ with $k-1$ improving move templates out of these profiles, by looking at each $s_i,s_{i+1}$ ($1\leq i < k$) pair and the respective moving agent $a$ of type $\mathcal{T}$. 
For each profile pair, we take the changing locations $L_{start}$ from $s_i$ and $L_{end}$ from $s_{i+1}$, where $a\in L_{start}$ and $a\in L_{end}$, and create $((s,t),\mathcal{T},1)$, with $s=(p(L_{start}),\numBakers_{L_{start}},\numMillers_{L_{start}})$ and $t=(p(L_{end}),\numBakers_{L_{end}},\numMillers_{L_{end}})$, as improving move template with multiplicity 1 for $\IMTF$.
If we create a template twice, we can merge them by adding their multiplicities.

Why is the resulting IMTF~$\IMTF$ cyclic?
We know that $\vec{s}_1 = \vec{s}_k$.
This means that each agent is at the same location as before, and thus every location is in the same state as before as well.
So after the $k-1$ moves all state changes of any location cancel out. 
This means location states are all needed as many times as they are produced, and the multiplicity of each location state is the same before and after the moves.
Since the $k-1$ moves in IRC~$\IRC$ were improving, the encoded templates for IMTF~$\IMTF$ are improving as well.

Next, we explain how to transform a cyclic IMTF $\IMTF$ into an IRC $\IRC$ ($\Leftarrow$).

Intuition: A cyclic IMTF encodes the moves needed for an IRC, but without the correct order of execution of the moves, and which agents and locations are used for specific moves.
So, by ordering the move templates and giving each location and agent an identity, we can create an IRC through repeated execution of the moves in the ordering.
This relies on the fact that agents and locations are permuted by this ordering, and a repeated execution of this permutation will result in a state identical to the starting state. 
It also only works for TU- or AU-BMGs, since there every agent of a type has the same cost for a given location.
This is needed in this current construction of the IMTF, as we do not differentiate the agents on how their different cost profile for each location looks like.

We are given a cyclic IMTF $\IMTF$ and create a game with an IRC~$\IRC$.
We pick an arbitrary move template ordering. 
This is possible, as we will create enough locations and agents so that every move from a template can be executed once.
For each of the $q$ occurrences represented by $((s,t),\mathcal{T},q)$, with $s=(p_s,b_s,m_s)$ and $t=(p_t,b_t,m_t)$, we create two locations $L_s$ and $L_t$ with $p(L_s) = p_s, p(L_t) = p_t$, with $\numBakers_{L_s}=b_s,\numBakers_{L_t}=b_t$ bakers, and $\numMillers_{L_s}=m_s,\numMillers_{L_t}=m_t$ millers.
If type $\mathcal{T}$ is baker, we reduce $\numBakers_{L_t}$ by one, if it is miller, we reduce $\numMillers_{L_t}$ by one. 
This way, we get the two target locations needed at the start of the move.
For each template moving from home for an agent of type $\mathcal{T}$, we add one agent of that type to the home location. 
After creating locations and agents for each move template, we order the agents and locations by their time of creation, so that everything can be uniquely identified. We call the resulting profile of this ordering $\profile_1$, the start of our IRC.

Since IMTF~$\IMTF$ is cyclic, by applying all move templates once on $\profile_1$ and moving one agent each (e.g. the one at a matching location with the smallest agent ID), we get a game state where every location state is present the same number of times, but a location with a fixed ID may end up in a different state.
This is possible, as we created enough locations to execute every template move as often as their multiplicity requires. On which copy of location state a move is executed does not interfere with the resulting location state multiplicities after all templates are executed, it merely changes which location ID and agent ID is used for the move.

Thus, on the location ordering, the move templates define a permutation $\sigma$ with order $m_\sigma$.
By applying the move templates in the picked template ordering $m_\sigma$ times, and storing each new strategy profile after every permutation, we end up in a game state where every location has the same state as in strategy-profile~$\vec{s}_1$.

Since we moved individual agents between the moves, some agents may be on different locations now.
This defines a second permutation $\pi$, this time of the agents, with order~$m_\pi$. 
Repeating all previous moves $m_\pi$ times, we then end up in a state where every agent is on the location it started, and every location is in the same state as initially.
Thus, the resulting strategy profile is identical to $\profile_1$, and all collected strategy profiles form an IRC.
\end{proof}

\corwithouthome*
\begin{proof}
Let $\IRC=(\vec{s}_1,\ldots,\vec{s}_k)$ be an IRC in a
TU-BMG $\Gamma$.
By \Cref{lemma:irc2imtf}, it induces a cyclic IMTF $\IMTF$
using the same regular location-state types as~$\IRC$.
The home-free IRC constructed below may belong to a different
TU-BMG obtained by replicating these regular location states.

For each agent type, cyclicity implies that the number of
regular-to-home occurrences equals the number of
home-to-regular occurrences.
Pair these occurrences within each type.
Consider one pair, consisting of a move from a regular source
state~$s$ to home and a move from home to a regular destination
state~$t$.
Since the first move is improving, the mover's utility in~$s$
is negative; since the second move is improving, the mover's
utility in~$t$ is positive.
Hence, the direct IMT from~$s$ to~$t$ is improving.

Replace the paired occurrences by this direct IMT.
Its changes to the regular location states are exactly the
combined changes of the two original occurrences, while the
home terms cancel.
Therefore cyclicity is preserved, and no new regular
location-state type is introduced.
Repeating this replacement removes all occurrences involving
home.

Applying \Cref{lemma:irc2imtf} to the resulting cyclic IMTF
gives a home-free IRC~$\IRC'$ in a possibly different TU-BMG.
It uses exactly the same regular location-state types as
$\IRC$.
\end{proof}

\obscoremultiplicity*
\begin{proof}
    Recall that $\varphi$ captures the parameters of a possible IRC instance, namely possible location costs $P$, and the maximum amount of bakers $B$ and millers $M$ at any location throughout the IRC. 

    Let $K$ be the number of rows that $A_\varphi$ has. Due to \Cref{lemma:irc2imtf}, it is enough to show that $A_\varphi^\top\lambda=0$ having a non-negative solution is equivalent to the existence of a cyclic IMTF among the location states $\mathcal{LS}_\varphi$.
    
    If $A_\varphi^\top\lambda=0$ has a non-zero solution $\lambda\geq0$, normalize it so that
    $\sum_{i=1}^K\lambda_i=1$. The resulting non-empty polytope
    \[
    \left\{\lambda\in\mathbb{R}^K :
    A_\varphi^\top\lambda=0,\ \lambda\geq0,\
    \sum_{i=1}^K\lambda_i=1\right\}
    \]
    is defined by rational constraints and therefore has a rational
    extreme point. Scaling this point by a common denominator yields a vector
    $\lambda^*\in\N_0^K\setminus\{\mathbf{0}\}$
    satisfying $A_\varphi^\top\lambda^*=0$.
    Now, every entry of $\lambda^{*}$ can be interpreted as the multiplicity of the respective IMT. 
    The so obtained IMTF is cyclic because every coordinate of
    $A_\varphi^\top\lambda^*$ is zero, i.e., every location state is
    produced as often as it is needed.

    Now assume that there is a cyclic IMTF that only uses state locations in $\mathcal{LS}_\varphi$. Define the vector $\lambda^{*}$ such that the $i$-th entry is the multiplicity of the $i$-th IMT. Since the IMTF is cyclic, we get that $A_\varphi^\top\lambda^{*} = 0$ following the same arguments as above. Also, the entries of $\lambda^{*}$ are non-negative as multiplicities in IMTFs are non-negative. Note that we used here that the IMTF only uses location states in $\mathcal{LS}_\varphi$ and, especially, no home locations.  
\end{proof}

\paragraph{Role of Gordan's lemma.}
For a finite AU-BMG $\Gamma$, let $A_\Gamma$ be the incidence
matrix whose rows are the IMTs instantiated by all improving
moves of $\Gamma$. Call a generalized ordinal potential
\emph{state-additive} if it is obtained by assigning a real
value to every state in the IMT encoding and summing these
values over the current state multiset. By construction,
$A_\Gamma F>0$ holds exactly when the weights $F$ define such
a potential for~$\Gamma$.

Suppose that some finite AU-BMG $\Gamma$ has no state-additive
generalized ordinal potential. Then the system
$A_\Gamma F>0$ is infeasible. By \Cref{lemma:gordan}, there is
a non-zero vector $\lambda\geq0$ satisfying
$A_\Gamma^\top\lambda=0$. The rational-to-integer argument
above and \Cref{lemma:irc2imtf} then yield an IRC in a
possibly larger, replicated AU-BMG. Conversely, an IRC rules
out every generalized ordinal potential. Hence, either every
finite AU-BMG has a state-additive generalized ordinal
potential, or some finite AU-BMG admits an IRC.

For the concrete two-cost certificate (\Cref{tab:IMTF-Cycle}), Gordan's lemma is not
needed once the vector $\lambda$ is given; its role is to
provide the preceding additive-potential-versus-cycle
alternative.

\section*{Missing Proofs from Section 5 - Optima and Quality of Equilibria}
\locationwelfare*
\begin{proof}
Recall that we call locations that include agents of both types mixed.

Consider a mixed location $L$ containing $b=\numBakers_L>0$ bakers and $m=\numMillers_L>0$ millers. 
The total ratio benefit of its bakers and millers is $b\frac{m}{b}+m\frac{b}{m}=b+m$.
Subtracting all participation costs gets the presented formula.
Note that at a one-type location every ratio benefit is zero, and summing over all locations results in a ratio benefit of at most $\numBakers+\numMillers$.
\end{proof}

\subsection*{Quality of Equilibria}
\poslowerbound*
\begin{proof}
    For $\numAgents=2$, the ratio is $1=\nicefrac{\numAgents}{2}$. Hence, assume $\numAgents\ge3$.
    Consider an instance with one miller, $\numAgents-1$ bakers, and two locations with LAU-cost $0.5<\cost< 1$.
    Following \Cref{obs:locationwelfare}, any state can have a social welfare of at most $\numAgents(1-\cost)=\numAgents-\numAgents\cost$.
    The only state with this utility is if every agent meets at $\location_1$.
    But since $\cost>0.5$, all bakers have utility of $\nicefrac{1}{\numBakers}-\cost<0$, and thus staying at home is improving for them.
    The only non-trivial equilibrium forms if exactly one baker and one miller meet at $\location_1$. This has a utility of $2(1-\cost)$, resulting in a price of stability lower bound of $\frac{\numAgents(1-\cost)}{2(1-\cost)}= \frac{\numAgents}{2}$.  
\end{proof}

The following statement about LAU games retains the useful part of the merging argument from the preliminary analysis. Since the resulting agent ratio is in between the two original ratios, stability is preserved (i.e., if both locations were part of an equilibrium, the merged location could also be part of that equilibrium).

\begin{lemma}[Merging mixed LAU locations]
\label{lem:combineStableLocations}
Let $0<\cost<1$. Suppose two mixed locations have populations $(b_1,m_1)$ and $(b_2,m_2)$, and every agent at both locations has non-negative utility. 
Then every agent also has non-negative utility  after the two populations are merged at one regular location. 
In particular, the utilities lie in between the utilities of the original agents of the respective types at the two locations.
\end{lemma}
\begin{proof}
Let $r_i=\nicefrac{b_i}{m_i}$. 
This location benefit ratio at location~$i$ is bounded by the location cost as
\[
    \cost\leq r_i\leq\frac{1}{\cost}.
\]
This holds because both bakers and millers have non-negative utility at $i$.
The ratio after merging is
\[
    \frac{b_1+b_2}{m_1+m_2}
    =\frac{m_1}{m_1+m_2}r_1
     +\frac{m_2}{m_1+m_2}r_2,
\]
a convex combination of $r_1$ and $r_2$. It therefore also belongs to $[\cost,\nicefrac{1}{\cost}]$, making the agents utilities lie between the original utilities of their type.
\end{proof}

\paragraph{Location-Agent-Uniform.}

\lemmaLAUPoS*
\begin{proof}
First, put all $\numMillers$ millers and $x^*$ bakers at one regular location, and leave the other bakers at home. Since $\cost<1$ and $\numBakers\geq\numMillers$, we have $x^*\geq\numMillers$. Hence every active miller has utility at least $1-\cost>0$. Every active baker has utility $\numMillers/x^*-\cost\geq0$. If $x^*<\numBakers$, maximality of $x^*$ gives $\frac{\numMillers}{x^*+1}<\cost$, 
so no further baker wants to enter. Moving to an empty regular location gives utility $-\cost<0$. Thus the constructed profile is a PNE.

It remains to prove optimality among all PNE. Because $\cost>0$, a one-type regular location cannot be active in a PNE: each agent there has negative utility and prefers home. Let $B^+$ and $M^+$ be the total numbers of active bakers and millers. At every stable mixed location~$\location$, baker stability with respect to home implies $\nicefrac{\millersCount_\location}{\bakersCount_\location}\geq\cost$, and hence $\bakersCount_\location\leq\nicefrac{\millersCount_\location}{\cost}$.
Summing over all mixed locations yields $B^+\leq\frac{M^+}{\cost}\leq\frac{\numMillers}{\cost}.$
Thus $B^+\leq x^*$ and $M^+\leq\numMillers$, so no PNE has more than $x^*+\numMillers$ active agents. By \Cref{obs:locationwelfare}, this proves the claimed maximum equilibrium welfare.
\end{proof}

\corLAUPoS*
\begin{proof}
Combining \Cref{obs:locationwelfare} and the previous \Cref{lemma:LAUPoS}, the ratio between the optimum and the socially best PNE (if wlog $\numBakers \geq \numMillers$) is 
\begin{equation}\label{eq:socialcostratio}
    \frac{\numBakers+\numMillers}{x^*+\numMillers}.
\end{equation}

For part (1), note that every instance with a positive optimum has at least one baker and one miller at a regular location. 
Since $p<1$, we know that $x^* \geq 1$ and thus also $x^*+\numMillers\geq 2$.
Therefore, the social cost ratio of every such instance, as given in \Cref{eq:socialcostratio}, can be upper bounded by $\nicefrac{n}{2}$.
With \Cref{thm:poslowerbound}, we get that the PoS among these instances is exactly $\nicefrac{n}{2}$.

If the populations are balanced, i.e., $\numBakers=\numMillers$, then $x^*=\numBakers$ since $p < 1$.
With this, the maximum social welfare from \Cref{lemma:LAUPoS} is equal to the social optimum summed over locations shown in \Cref{obs:locationwelfare}, and thus part (2) also holds.
\end{proof}

\paragraph{Agent-Uniform.}
\thmAUQuality*
\begin{proof}
Let $L^*$ be a regular location with the smallest cost $\cost^*<1$. 
Choose a coordinate-wise maximal feasible pair of positive integers $(b,m)$, within the available populations, satisfying $\min\{\nicefrac{m}{b},\nicefrac{b}{m}\}\geq\cost^*$.
Such a pair exists because $(1,1)$ is feasible.
Place $b$ bakers and $m$ millers at $L^*$ and everybody else at home. 
The active agents have non-negative utility, and maximality prevents any additional agent from profitably entering.
No active agent prefers an empty location, whose cost is at least $\cost^*$. 
Thus, the profile is a PNE. 
It has welfare at least $2(1-\cost^*)$, while the optimum has welfare $\numAgents(1-\cost^*)$. Hence, the price of stability is at most $\numAgents/2$, and the LAU lower-bound instance from \Cref{thm:poslowerbound} proves tightness.
\end{proof}
\paragraph{Location-Type-Uniform.}
\thmLTUInfinitePoS*
\begin{proof}
Consider an instance with one baker, one miller, and one regular location with baker price $\cost^\bakers=\varepsilon$ and miller price $\cost^\millers=1+\varepsilon$, for some $0<\varepsilon<1/2$. The mixed profile is socially optimal with a social welfare of $1-2\varepsilon>0$.
However, the miller has a utility of $-\varepsilon$ and thus strictly prefers home. A profile with only one active agent is also unstable, since that agent has negative utility. Hence, all-home is the unique PNE and has welfare zero.
\end{proof}
For TU and G games, the home option could be replaced by a second location with uniform cost $\cost=1-\varepsilon$, resulting in an arbitrarily large PoS ratio even when only considering non-trivial equilibia.

\subsection{Computing Socially Optimal Profiles}
If one type is empty or there is no regular location, 
every regular location is one-type and has non-positive welfare, so all-home is optimal.
Hence, throughout this subsection, assume that both types are non-empty and that a regular location exists.
\paragraph{Location-Uniform.}

For LU games with a common cost $\cost_a$ for every agent $a$, we give a linear-time algorithm for computing an optimum in \Cref{thm:LUOPT}. 

\begin{lemma}
\label{lemma:LUSingleLocation}
In every LU game, there exists a social optimum where at most one regular location is mixed and the rest is empty.
\end{lemma}
\begin{proof}
Let $\profile^*$ be an optimum of a given LU game. If $\SW(\profile^*)=0$, then the all-home profile is an optimum with at most one mixed regular location.
Otherwise, if $\SW(\profile^*)>0$, at least one location $L$ is mixed.
Since every agent's cost is independent of the chosen regular location, moving all agents to $L$ preserves every selected agent's contribution of $1-\cost_a$ and therefore preserves welfare. One-type locations can be emptied without decreasing welfare.
\end{proof}

\thmLUOPT*
\begin{proof}
Let $B^*$ and $M^*$ be the set of bakers and millers in the game that have a location cost that is strictly smaller than $1$. 
Then, we show that the following cases are correctly handled:
\begin{enumerate}
    \item If both $B^*$ and $M^*$ are non-empty, the optimal welfare is
    \[
        |B^*|+|M^*|
        -\sum_{b\in B^*}\cost_b
        -\sum_{m\in M^*}\cost_m.
    \]
    \item If, without loss of generality, $B^*$ is non-empty and $M^*$ is empty, let $m^*$ be a cheapest miller. The optimal welfare is
    \[
        \max\left\{0,
        |B^*|+1-\sum_{b\in B^*}\cost_b-\cost_{m^*}
        \right\}.
    \]
    \item If both sets are empty, the optimal welfare is zero.
\end{enumerate}
By \Cref{lemma:LUSingleLocation}, it suffices to choose a set of bakers and a set of millers, both non-empty, and place all selected agents at one regular location. Every selected agent~$a$ contributes $1-\cost_a$ to welfare.

If both $B^*$ and $M^*$ are non-empty, every agent in these sets has positive contribution, so all of them are selected, while no negative-contribution agent is useful. If only $B^*$ is non-empty, every baker in $B^*$ is selected and one miller is needed for the location benefit; choosing a cheapest miller maximizes the welfare. 
This profile is used only if its welfare is positive, otherwise all-home is optimal. 
The symmetric case is identical. If both sets are empty, every possible selected agent has non-positive contribution, so all-home is optimal. The required sets, sums, and cheapest agents are found in linear time depending on the number of agents $\numAgents$.
\end{proof}

\paragraph{Agent-Uniform.}
Similar to LU games, where the cost only depends on the specific agent, there is also a simple linear-time algorithm for computing the optimum in AU games, where the cost only depends on the location. 
Note that, this algorithm, described in the following \Cref{lemma:AUOPT}, is linear in the number of locations, not in the number of agents as in \Cref{thm:LUOPT} for LU games.

\begin{restatable}{lemma}{lemmaAUOPT}
    \label{lemma:AUOPT}
    A social optimum of an AU instance can be found in $\Oh{|\locations|}$ time.
\end{restatable}
\begin{proof}
    Following \Cref{obs:zeroWelfareOpt}, the social optimum is $0$, if all participation costs are at least $1$. In this case, the all-home profile is a socially optimum profile.
    Otherwise, the cheapest price that a location charges is strictly smaller than $1$. Let $L^*$ be that location and $p^*$ its price.
    \Cref{obs:locationwelfare} implies that every mixed location $L$ in a profile contributes $(\bakersCount_\location+\millersCount_\location)
    (1-\cost(\location))$ to its social welfare. 
    Thus, moving all agents to $L^*$ maximizes the social welfare in this case and yields an optimum value of $\numAgents(1-\cost^*)$.
\end{proof}
This algorithm can be generalized to work for TU games as well, as the following section statements show.

\paragraph{Type-Uniform.}
For each regular location~$\location$, let $\cost^\bakers(\location)$ and $\cost^\millers(\location)$ denote the cost for bakers and millers respectively.

\begin{lemma}
\label{lem:TUAtMostTwoLocations}
Every TU instance has a social optimum using at most two mixed regular locations.
\end{lemma}
\begin{proof}
Take a social optimum and remove all one-type locations. Among its mixed locations, let $L_B$ minimize the baker cost and let $L_M$ minimize the miller cost. If $L_B=L_M$, move every active agent to this location; no agent's welfare contribution decreases.

Suppose $L_B\neq L_M$. Keep one miller at $L_B$ and one baker at $L_M$. Move every remaining active baker to $L_B$, and every remaining active miller to $L_M$. Both locations remain mixed. Every moved baker weakly decreases its participation cost, and every moved miller does the same. All other mixed locations become empty, so welfare does not decrease. The resulting profile is also optimal and uses only $L_B$ and $L_M$.
\end{proof}

\thmTUOptimalWelfare*
\begin{proof}
By \Cref{lem:TUAtMostTwoLocations}, it suffices to inspect
profiles using one or two mixed locations.
If $\min\{\numBakers,\numMillers\}<2$, two mixed locations are
impossible, so the one-location scan already suffices.
Hence, in the two-location case, assume
$\numBakers,\numMillers\geq2$.
We will first explain how to place agents at one or two chosen
locations, then how these locations are found.

For one chosen location, place at least one agent of each type there (enable the gain the location benefits). Every remaining baker is added exactly when $1-\cost^\bakers(\location)>0$, and every remaining miller is handled analogously.

For two distinct chosen locations, place one baker and one miller at each to enable location benefits. Every remaining baker goes to the chosen location with smaller baker cost if that cost is below one, and otherwise stays home. 
Every remaining miller is assigned analogously. 
This is the best profile using the chosen one- or two-location set because, after the required agents are fixed, each remaining agent's welfare contribution is independent of all other agents. 
We also compare every candidate with all-home.

Enumerating all one-location choices and keeping the best profile takes $\Oh{|\locations|}$ time. 

For the two-location choices, a naive approach would need
$\Oh{|\locations|^2}$ time. However, after comparing with all
one-location profiles and the all-home profile, it suffices to
consider profiles that assign $\numBakers-1$ bakers and one
miller to one location, and one baker and $\numMillers-1$
millers to another. Indeed, if both types prefer the same one of
the two locations, merging the two anchor agents into that
location weakly improves welfare; if one type prefers home,
deleting the other mixed location yields a weakly better
one-location profile.

We therefore find, in one scan, a location maximizing the welfare
of $\numBakers-1$ bakers and one miller, and, in another scan, a
location maximizing the welfare of one baker and
$\numMillers-1$ millers. If the two maximizing locations are
distinct, together they form the best two-location profile. If
they coincide, placing all agents at this location attains the
sum of the two maximum values and therefore weakly dominates
every two-location profile. Thus, together with the one-location
profiles and the all-home profile, an optimum is found in
$\Oh{|\locations|}$ time.
\end{proof}
\section*{Table of the Improving Move Templates}
\Cref{tab:IMTF-Cycle} encodes the IMTF used in \Cref{lem:AU-IRC}.
Each row encodes one move template.
The different columns encode the following parts:
\begin{itemize}
    \item \texttt{id}: identifier for each move template (0 to 909),
    \item \texttt{T}: type of the agent moving (B for baker, M for miller),
    \item \texttt{Q}: multiplicity, how often the move template in this row needs to be instantiated, 
    \item \texttt{source\_start, source\_end}: location states (costs, number of bakers and millers) where the agent moves away from, before and after the move,
    \item \texttt{target\_start, target\_end}: location states (costs, number of bakers and millers) where the agent moves to, before and after the move,
    \item \texttt{old\_utility, new\_utility}: utility of the agent before and after the move,
    \item \texttt{gain}: how much the utility increased. This is always positive, as all moves are improving.
\end{itemize}
\onecolumn
\begin{longtable}[c]{c|c|c|c|c|c|c|c|c|c}
\caption{Representation of the IMTF used for \Cref{lem:AU-IRC}, each row is one move template.\label{tab:IMTF-Cycle}}\\
id&	T&	Q&	source\_start&	source\_end&	target\_start&	target\_end&	old\_utility&	new\_utility&	gain\\\hline
\endfirsthead
id&	T&	Q&	source\_start&	source\_end&	target\_start&	target\_end&	old\_utility&	new\_utility&	gain\\\hline
\endhead
0&	B&	20&	(0, 1, 1)&	(0, 0, 1)&	(\nicefrac{37}{170}, 8, 11)&	(\nicefrac{37}{170}, 9, 11)&	1&	\nicefrac{1537}{1530}&	\nicefrac{7}{1530}\\
1&	B&	3&	(0, 1, 1)&	(0, 0, 1)&	(\nicefrac{37}{170}, 12, 16)&	(\nicefrac{37}{170}, 13, 16)&	1&	\nicefrac{2239}{2210}&	\nicefrac{29}{2210}\\
2&	B&	12&	(0, 1, 1)&	(0, 0, 1)&	(\nicefrac{37}{170}, 17, 22)&	(\nicefrac{37}{170}, 18, 22)&	1&	\nicefrac{1537}{1530}&	\nicefrac{7}{1530}\\
3&	B&	5&	(0, 1, 1)&	(0, 0, 1)&	(\nicefrac{37}{170}, 21, 27)&	(\nicefrac{37}{170}, 22, 27)&	1&	\nicefrac{944}{935}&	\nicefrac{9}{935}\\
4&	B&	10&	(0, 2, 1)&	(0, 1, 1)&	(\nicefrac{37}{170}, 10, 8)&	(\nicefrac{37}{170}, 11, 8)&	\nicefrac{1}{2}&	\nicefrac{953}{1870}&	\nicefrac{9}{935}\\
5&	B&	6&	(0, 2, 1)&	(0, 1, 1)&	(\nicefrac{37}{170}, 17, 13)&	(\nicefrac{37}{170}, 18, 13)&	\nicefrac{1}{2}&	\nicefrac{386}{765}&	\nicefrac{7}{1530}\\
6&	B&	6&	(0, 2, 1)&	(0, 1, 1)&	(\nicefrac{37}{170}, 24, 18)&	(\nicefrac{37}{170}, 25, 18)&	\nicefrac{1}{2}&	\nicefrac{427}{850}&	\nicefrac{1}{425}\\
7&	B&	4&	(0, 2, 1)&	(0, 1, 1)&	(\nicefrac{37}{170}, 28, 21)&	(\nicefrac{37}{170}, 29, 21)&	\nicefrac{1}{2}&	\nicefrac{2497}{4930}&	\nicefrac{16}{2465}\\
\end{longtable}

\end{document}